\documentclass[amsmath,trackchanges]{aastex702}
\revised{\today}
\shorttitle{G192.16 B-field}
\shortauthors{Lyo et al.}

\begin{document}

\title{The JCMT BISTRO Survey: Magnetic Fields across Multiple Scales in the Massive Protostellar System G192.16-03.82

\footnote{Released on September, 2026}}

\author[0000-0002-9907-8427]{A-Ran~Lyo}
\affiliation{Korea Astronomy and Space Science Institute, 776 Daedeokdae-ro, Yuseong-gu, Daejeon 34055, Republic of Korea}
\email[show]{arl@kasi.re.kr}

\author[0000-0002-1229-0426]{Jongsoo Kim}
\affiliation{Korea Astronomy and Space Science Institute, 776 Daedeokdae-ro, Yuseong-gu, Daejeon 34055, Republic of Korea}
\email{jskim@kasi.re.kr}

\author[0000-0001-7474-6874]{Sarah Sadavoy}
\affiliation{Department for Physics, Engineering Physics and Astrophysics, Queen's University, Kingston, ON, K7L 3N6, Canada}
\email{sarah.sadavoy@queensu.ca}

\author[0000-0002-6773-459X]{Doug Johnstone}
\affiliation{NRC Herzberg Astronomy and Astrophysics, 5071 West Saanich Road, Victoria, BC V9E 2E7, Canada}
\affiliation{Department of Physics and Astronomy, University of Victoria, Victoria, BC V8W 2Y2, Canada}
\email{doug.johnstone@gmail.com}

\author[0000-0002-8234-6747]{Takashi Onaka}
\affiliation{Department of Astronomy, Graduate School of Science, The University of Tokyo, 7-3-1 Hongo, Bunkyo-ku, Tokyo 113-0033, Japan}
\email{onaka@astron.s.u-tokyo.ac.jp}

\author[0000-0002-9289-2450]{James Di Francesco}
\affiliation{NRC Herzberg Astronomy and Astrophysics, 5071 West Saanich Road, Victoria, BC V9E 2E7, Canada}
\affiliation{Department of Physics and Astronomy, University of Victoria, Victoria, BC V8W 2Y2, Canada}
\email{James.DiFrancesco@nrc-cnrc.gc.ca}

\author[0000-0002-0859-0805]{Simon~Coud\'{e}}
\affiliation{National Astronomical Observatory of Japan, National Institute of Natural Sciences, 2-21-1 Osawa, Mitaka, Tokyo 181-8588, Japan}
\email{simoncoude@gmail.com}

\author[0000-0002-1959-7201]{Doris Arzoumanian}
\affiliation{Institute for Advanced Study, Kyushu University, Japan}
\affiliation{Department of Earth and Planetary Sciences, Faculty of Science, Kyushu University, Nishi-ku, Fukuoka 819-0395, Japan}
\email{arzoumanian.doris.958@m.kyushu-u.ac.jp}

\author[0000-0002-6529-202X]{Mark G. Rawlings}
\affiliation{National Radio Astronomy Observatory, 520 Edgemount Road, Charlottesville, VA 22903, USA}
\affiliation{East Asian Observatory, 660 N. A'oh\={o}k\={u} Place, University Park, Hilo, HI 96720, USA}
\email{m.rawlings@eaobservatory.org}

\author[0000-0003-2777-5861]{Patrick~ M.~Koch}
\affiliation{Academia Sinica Institute of Astronomy and Astrophysics, No.1, Sec. 4., Roosevelt Road, Taipei 10617, Taiwan}
\email{pmkoch@asiaa.sinica.edu.tw}

\author[0000-0002-0794-3859]{Pierre~Bastien}
\affiliation{Centre de recherche en astrophysique du Qu\'{e}bec \& d\'{e}partement de physique, Universit\'{e} de Montr\'{e}al, QC, H2V OB3, Canada}
\email{Bastien@astro.umontreal.ca}

\author[0000-0001-6524-2447]{David Berry}
\affiliation{Department of Physics, University of Bath, Claverton Down, Bath, BA2 7AY, United Kingdom}
\affiliation{East Asian Observatory, 660 N. A'oh\={o}k\={u} Place, University Park, Hilo, HI 96720, USA}
\email{davidstuartberry@gmail.com}

\author[0000-0003-2017-0982]{Thiem~Hoang}
\affiliation{Korea Astronomy and Space Science Institute, 776 Daedeokdae-ro, Yuseong-gu, Daejeon 34055, Republic of Korea}
\affiliation{University of Science and Technology, Korea, 217 Gajeong-ro, Yuseong-gu, Daejeon 34113, Republic of Korea} 
\email{thiemhoang@kasi.re.kr}

\author[0000-0003-0646-8782]{Ray Furuya}
\affiliation{Institute of Liberal Arts and Sciences, Tokushima University, Minami Jousanajima-machi 1-1, Tokushima 770-8502, Japan} 
\email{rsf@tokushima-u.ac.jp}

\author[0000-0001-7491-0048]{Tyler L.~Bourke}
\affiliation{SKA Organisation, Jodrell Bank, Lower Withington, Macclesfield, SK11 9FT, UK}
\email{Tyler.Bourke@skao.int}

\author[0000-0003-0014-1527]{Eun Jung Chung}
\affiliation{Korea Astronomy and Space Science Institute, 776 Daedeokdae-ro, Yuseong-gu, Daejeon 34055, Republic of Korea}
\email{ejchung@kasi.re.kr}

\author[0000-0003-4022-4132]{Woojin Kwon}
\affiliation{Department of Earth Science Education, Seoul National University, 1 Gwanak-ro, Gwanak-gu, Seoul 08826, Republic of Korea}
\affiliation{SNU Astronomy Research Center, Seoul National University, 1 Gwanak-ro, Gwanak-gu, Seoul 08826, Republic of Korea}
\email{wkwon@snu.ac.kr}

\author[0000-0002-5286-2564]{Tie Liu}
\affiliation{Shanghai Astronomical Observatory, Chinese Academy of Sciences, 80 Nandan Road, Shanghai 200030, China}
\email{liutie@shao.ac.cn}

\author[0000-0002-6668-974X]{J.-W. Wang}
\affiliation{Academia Sinica Institute of Astronomy and Astrophysics, No. 1, Sec. 4, Roosevelt Road, Taipei 10617, Taiwan}
\email{jwwang@gapp.nthu.edu.tw}

\author[0000-0003-1140-2761]{Derek~Ward-Thompson}
\affiliation{Jeremiah Horrocks Institute, University of Lancashire, Preston PR1 2HE, UK}
\email{DWard-Thompson@lancashire.ac.uk}

\author[0000-0002-3179-6334]{Chang Won Lee}
\affiliation{Korea Astronomy and Space Science Institute, 776 Daedeokdae-ro, Yuseong-gu, Daejeon 34055, Republic of Korea}
\affiliation{University of Science and Technology, Korea, 217 Gajeong-ro, Yuseong-gu, Daejeon 34113, Republic of Korea}
\email{cwl@kasi.re.kr}

\author[0000-0001-8749-1436]{Mehrnoosh Tahani}
\affiliation{Department of Physics \& Astronomy, University of South Carolina, Columbia, SC 29208, USA}
\email{mehrnoosh.ta@gmail.com}

\author[0000-0002-2808-0888]{Pham Ngoc~Diep}
\affiliation{Vietnam National Space Center, Vietnam Academy of Science and Technology, 18 Hoang Quoc Viet, Hanoi, Vietnam}
\email{pndiep@vnsc.org.vn}

\author[0000-0002-5913-5554]{Nguyen Bich Ngoc}
\affiliation{Vietnam National Space Center, Vietnam Academy of Science and Technology, 18 Hoang Quoc Viet, Hanoi, Vietnam}
\email{capi37capi@gmail.com}

\author[0000-0003-4761-6139]{Chakali Eswaraiah}
\affiliation{Department of Physical Sciences, Indian Institute of Science Education and Research (IISER) Mohali, Knowledge City, Sector 81, SAS Nagar 140306, Punjab, India}
\email{eswaraiahc@iisermohali.ac.in}

\author[0000-0001-7866-2686]{Jihye~Hwang}
\affiliation{Institute for Advanced Study, Kyushu University, Japan}
\affiliation{Department of Earth and Planetary Sciences, Faculty of Science, Kyushu University, Nishi-ku, Fukuoka 819-0395, Japan}
\email{hwang.jihye.514@m.kyushu-u.ac.jp}

\author[0000-0002-4154-4309]{Xindi Tang}
\affiliation{State Key Laboratory of Radio Astronomy and Technology, Xinjiang Astronomical Observatory, Chinese Academy of Sciences, 150 Science 1-Street, Urumqi, Xinjiang 830011, China}
\affiliation{Xinjiang Key Laboratory of Radio Astrophysics, Urumqi 830011, China}
\affiliation{University of the Chinese Academy of Sciences, Beijing 100080, China}
\email{xindi737@126.com}

\author[0000-0001-7379-6263]{Ji-Hyun Kang}
\affiliation{Korea Astronomy and Space Science Institute, 776 Daedeokdae-ro, Yuseong-gu, Daejeon 34055, Republic of Korea}
\email{jkang@kasi.re.kr}

\author[0000-0002-8557-3582]{Kate Pattle}
\affiliation{Department of Physics and Astronomy, University College London, WC1E 6BT London, UK}
\email{k.pattle@ucl.ac.uk}

\author[0000-0001-5522-486X]{Shih-Ping~Lai}
\affiliation{Institute of Astronomy and Department of Physics, National Tsing Hua University, Hsinchu 30013, Taiwan}
\affiliation{Academia Sinica Institute of Astronomy and Astrophysics, No.1, Sec. 4., Roosevelt Road, Taipei 10617, Taiwan}
\email{slai@phys.nthu.edu.tw}

\author[0000-0002-5093-5088]{Keping Qiu}
\affiliation{School of Astronomy and Space Science, Nanjing University, 163 Xianlin Avenue, Nanjing 210023, China}
\email{kpqiu@nju.edu.cn}

\author[0000-0002-5881-3229]{David~Eden}
\affiliation{Armagh Observatory and Planetarium, College Hill, Armagh BT61 9DG, UK}
\email{davidedenastronomy@gmail.com}

\author[0000-0002-5391-5568]{Fr\'ed\'erick Poidevin}
\affiliation{Instituto de Astrof'sica de Canarias, V{\'i}a L{\'a}ctea, 38205 La Laguna, Tenerife, Spain}
\affiliation{Universidad de La Laguna, Departamento de Astrof{\'i}sica, 38206 La Laguna, Tenerife, Spain}
\email{frederick.poidevin@iac.es}





\begin{abstract}
We present JCMT POL-2 polarization observations at 450 and 850~$\mu$m toward G192.16$-$03.82, a massive star-forming region hosting a B-type young stellar object with a $\sim7$~pc bipolar outflow and a $\sim70$~AU accretion disk. We investigate magnetic-field properties on $\sim0.1$--$0.4$~pc scales and the wavelength dependence of dust polarization. Using the Davis--Chandrasekhar--Fermi method, we derive median values of $B_{\rm pos}=156\pm37~\mu$G, $\lambda=0.15\pm0.05$, and $\mathcal{M}_{A}=0.41\pm0.12$, indicating predominantly magnetically subcritical and sub-Alfv\'enic conditions. Toward the central $\sim0.1$~pc, $\lambda$ and $\mathcal{M}_{A}$ increase to $\sim1.0$ and $\sim1.4$, respectively, suggesting an increasing influence of gravity and turbulence. The large-scale magnetic field is aligned with the bipolar outflow, contrasting with the nearly perpendicular orientation observed on smaller scales. The field also follows the curved outflow cavity walls, while comparable magnetic and outflow kinetic energy densities suggest possible dynamical coupling. The polarization fraction decreases with increasing intensity at both wavelengths, with Rician-mean depolarization indices of $\alpha_{450,\rm R}=0.77\pm0.02$ and $\alpha_{850,\rm R}=0.69\pm0.02$. The median polarization fraction ratio, $P(850)/P(450)=0.82\pm0.23$, suggests a relatively flat spectrum within uncertainties, but decreases toward the embedded YSOs, potentially reflecting radiation-dependent grain alignment and dust properties. Our results suggest that magnetic fields regulate the cloud on larger scales, while gravity, turbulence, and outflow feedback become increasingly important near the central protostar.

\end{abstract}


\section{Introduction}
Observational and theoretical studies have shown that the structure and strength of magnetic fields are closely linked to the physical properties of the interstellar medium across a wide range of scales, from Galactic environments to individual star-forming cores \citep[and references therein]{pattle2023}. For example, \citet{tahani2022a,tahani2022b} demonstrated that the magnetic-field morphology in the Orion and Perseus molecular clouds retains an imprint of the Galactic-scale magnetic field. Within filamentary molecular clouds---the primary sites of star formation---the magnetic-field structure is strongly correlated with gas density \citep{cox2016,planck2016,kusune2019}. On core scales, numerical simulations predict that strong magnetic fields can suppress fragmentation \citep{commercon2011}, thereby favoring the formation of massive stars over low-mass stellar clusters.
Large-scale magnetic fields are therefore expected to shape the formation of individual stars end-to-end from the early formation of magnetized, rotating disks (via angular-momentum redistribution during collapse) to the launching of magnetically collimated outflows and jets \citep[and references therein]{pudritz2019}.

A particularly useful diagnostic for probing the role of magnetic fields in the early stages of core collapse is the relative alignment between the magnetic field orientation and the direction of bipolar outflows, which may trace the rotational axis of the dense protostellar core. 
Theoretically, in environments with strong magnetic fields, magnetic braking is expected to efficiently regulate angular momentum, leading to a close alignment between the magnetic field and the outflow direction \citep{mouschovias1979, allen2003, machida2006}, and suppressing the formation of large-scale rotational disks \citep{joos2012, li2013}. In contrast, in weak magnetic field environments, turbulence can play a more dominant role, resulting in poor alignment and enabling the formation of large circumstellar disks.

Observationally, the results on field-outflow alignment vary with spatial scale. For instance, \citet{chapman2013} reported a strong alignment between magnetic fields and outflows at the $\sim$0.1~pc scale in a sample of seven low-mass protostellar cores. However, studies at smaller spatial scales ($\sim$1000~AU) found little or no correlation in a sample of $\sim$20-30 low-mass protostars \citep{hull2013, hull2014, hull2019}. More recently, \citet{yen2021} analyzed James Clerk Maxwell Telescope (JCMT) POL-2 850~$\mu$m polarization data toward 62 Class~0 and Class~I protostars and found that the outflow directions are misaligned by around $50^{\circ} \pm 15^{\circ}$ with respect to the magnetic field orientation at spatial scales of 0.05--0.5~pc.

Furthermore, \citet{yen2021} found no significant correlation between the magnetic field-outflow alignment and disk size, in contrast to theoretical expectations. This apparent lack of correlation likely reflects the complex interplay among multiple physical processes during star formation. While magnetic fields are recognized as important regulators of core dynamics, they are not the sole factors driving the evolution of protostellar systems. Instead, a combination of physical mechanisms -- including turbulence, gravitational infall, and feedback from outflows -- collectively shape the formation and evolution of protostars.

In particular, strong magnetized outflows, which typically extend over distances ranging from a few to tens of parsecs, can significantly influence the large-scale structure of their parent molecular clouds by altering local physical conditions \citep{bally2016}. Thus, studying the magnetic field configurations associated with such large-scale, energetic outflows provides valuable insights not only into the nature of the star formation processes from which they originate, but also into the broader dynamics of star formation within molecular clouds.

G192.16$-$3.82 (IRAS~05553+1631; hereafter G192.16) is one of the best-studied massive star-forming regions, well known for its powerful and energetic bipolar outflow. It is a binary protostellar system consisting of G192.16~S1 and G192.16~N, separated by approximately $0.5\arcsec$ \citep{shepherd1999}, and is located within the Gemini~OB1 giant molecular cloud complex \citep{carpenter1995}. It is located at a distance of $1.52 \pm 0.08$~kpc \citep{shiozaki2011}. Observations of the CO~(1--0) transition reveal a bipolar molecular outflow with a projected extent of $\sim$2~pc, in which the blueshifted lobe extends $\sim$1.4~pc to the east, while the redshifted lobe reaches $\sim$0.7~pc to the west \citep{shepherd1998}. Optical and near-infrared observations further show that the associated Herbig--Haro objects, HH~396 and HH~397, driven by the B3-type massive protostar G192.16~S1, extend to projected distances of up to $\sim$7~pc from the driving source \citep{devine1999,boley2019}.
 
G192.16 is also notable for being one of the few massive young stellar objects known to harbor a compact accretion disk, with a radius of $\sim$70~AU, based on high-resolution VLA 22~GHz H$_2$O maser and VLBA 7~mm continuum observations \citep{shepherd1999, shepherd2001}. These properties make G192.16 an ideal target for studying the role of magnetic fields in the disk-outflow system of massive protostars, and a prime object in the BISTRO-3 (B-fields In STar-forming Region Observations) survey.

Previous studies of magnetic fields in G192.16 using Submillimeter Array (SMA) polarization observations at 0.88~mm, with an angular resolution of $2.22\arcsec \times 1.74\arcsec$ (corresponding to $\sim$3000~AU), revealed that the magnetic field orientation is perpendicular to the outflow axis \citep{liu2013, zhang2014}. They suggest that the magnetic fields are being dragged by the central rotating disk. Although the spatial resolution was not sufficient to resolve the disk directly, the study provided valuable insight into the interaction between magnetic fields and disk dynamics. However, due to the limited number of detected polarization vectors, quantitative estimates of key magnetic properties $-$ such as the magnetic field strength $-$ were not obtainable, limiting a deeper investigation into the magnetic regulation of star formation in this region.

Using the POL-2 polarimeter and SCUBA-2 camera on the JCMT, we derive the magnetic field strength in this massive star-forming region with an angular resolution of 14.1$\arcsec$ (corresponding to $\sim$0.1~pc), which is sufficient to examine both the outflows and the central star-forming area. 

We describe the observations and data reduction in Section~\ref{sec:observation}. In Section~\ref{sec:Bfield_strength}, we derive the magnetic field strength distribution across the central $\sim$0.4~pc region. In Section~\ref{sec:dynamical_property}, we analyze the role of the magnetic field in comparison with gravitational and turbulent energies. The morphology of the magnetic field and its relation to outflow activity and the surrounding environment are discussed in Section~\ref{sec:morphology}. Additionally, we investigate the dust properties using both 450~$\mu$m and 850~$\mu$m polarization data in Section~\ref{sec:polarization}. Finally, we summarize our findings in Section~\ref{sec:summary}.

\section{Observations and Data Reduction} \label{sec:observation}

Simultaneous 450~$\mu$m and 850~$\mu$m dust polarization observations were conducted toward G192.16, using the POL-2/SCUBA-2 instrument on the JCMT. The reference position was R.A. = $05^h58^m13.53\fs$, Dec. = $+16\degr31\arcmin59\farcs$29 (J2000). G192.16 was observed 26 times between June 6, 2020, and November 21, 2021, under Band 2 to Band 4 weather conditions ($0.058 < \tau_{225~\rm GHz} < 0.137$) for a total on-source time of 13.3 hours, using the POL-2-DAISY mode, which produces 12 arcmin diameter maps \citep{friberg2016}. At 850~$\mu$m, 24 scans were used due to malfunctioning data in two scans. The achieved rms noise level in the 850~$\mu$m Stokes  $I$, $Q$, and $U$ maps is $\sim$0.75~mJy~beam$^{-1}$ at 12$\arcsec$ pixel size within the central 3-arcmin-diameter region. For the 450~$\mu$m Stokes $I$ map, the rms noise is  $\sim$4.33~mJy~beam$^{-1}$, and for the $Q$ and $U$ maps, $\sim$3.56~mJy~beam$^{-1}$. Spatial resolutions are 14.1$\arcsec$ ($\sim$0.1~pc at 1.52~kpc) at 850~$\mu$m and 9.6$\arcsec$ ($\sim$0.07~pc) at 450~$\mu$m.

The POL-2 data were reduced using the \texttt{pol2map} script within the SMURF package \citep{berry2005, chapin2013}. Raw timestream data were first converted into separate Stokes $I$, $Q$, and $U$ timestreams using \texttt{calcqu}. An initial co-added Stokes $I$ map was then generated from the Stokes $I$ timestreams using the iterative mapmaker \texttt{makemap}. Final Stokes $I$, $Q$, and $U$ maps were produced with the \texttt{skyloop} task, which runs \texttt{makemap} iteratively on the full set of 24 observations at 850~$\mu$m and 26 observations at 450~$\mu$m, thereby minimizing residual artifacts. The initial Stokes $I$ map was used to define a mask identifying regions of significant astrophysical emission \citep{mairs2015}. The final co-added maps were subsequently corrected for small pointing offsets between individual observations.

\setcounter{footnote}{0}
Instrumental polarization (IP) was estimated from the final Stokes $I$ map using the ``2019 August'' IP model provided by the observatory\footnote{\url{https://www.eaobservatory.org/jcmt/wp-content/uploads/sites/2/2019/08/pol2ipcor.pdf}}. The estimated IP was approximately 1.5\% at 450~$\mu$m and 2.3\% at 850~$\mu$m, with a slight dependence on elevation, and was removed from all observations prior to map co-addition.

The final Stokes $I$, $Q$, and $U$ maps, produced with a pixel size of $4\arcsec$, were combined using the \texttt{pol2stack} task to generate the polarization vector catalog. All maps were calibrated in units of Jy~beam$^{-1}$ using flux conversion factors (FCFs) of 668~mJy~pW$^{-1}$ at 850~$\mu$m and 925~mJy~pW$^{-1}$ at 450~$\mu$m \citep{mairs2021}. These FCFs include the additional transmission losses introduced by inserting the POL-2 polarimeter into the SCUBA-2 optical path, corresponding to correction factors of 1.35 at 850~$\mu$m and 1.96 at 450~$\mu$m.

For the 450~$\mu$m data, we used the \texttt{SMOOTH450} parameter in \texttt{pol2map} to convolve the map from its native $9.6\arcsec$ beam to a $14.1\arcsec$ beam, matching the 850~$\mu$m resolution and enabling direct comparison between the two wavelengths. We then binned both maps to $12\arcsec$ pixels using $3\times3$ binning to improve the signal-to-noise ratio. All subsequent analyses in this paper are based on these final $12\arcsec$-pixel maps.

The polarization angle ($\theta$) and polarization fraction ($P$) used throughout this paper are defined as

\begin{equation}
\theta = \frac{1}{2}\tan^{-1}\left(\frac{U}{Q}\right),
\end{equation}

\begin{equation}
P = \frac{\sqrt{Q^{2}+U^{2}}}{I},
\end{equation}
where the polarization angle is measured from north and increases toward the east.
To correct for the positive bias introduced by noise, the debiased polarization fraction is calculated as

\begin{equation}
P_{\rm db}
=
\frac{\sqrt{Q^{2}+U^{2}-\frac{1}{2}\left[(\delta Q)^{2}+(\delta U)^{2}\right]}}{I},
\end{equation}
where $\delta I$, $\delta Q$, and $\delta U$ are the measurement uncertainties in the Stokes $I$, $Q$, and $U$ maps, respectively.
The uncertainty in the debiased polarization fraction is given by

\begin{equation}
\delta P_{\rm db}
=
\frac{1}{P_{\rm db}I^{2}}
\sqrt{
Q^{2}(\delta Q)^{2}
+
U^{2}(\delta U)^{2}
+
P_{\rm db}^{4}I^{2}(\delta I)^{2}
}.
\end{equation}
We use the debiased polarization data for all magnetic field analyses, whereas the non-debiased polarization data are adopted when applying a Rician noise model to investigate the relationship between polarization fraction and total intensity. Further details of the data reduction and polarization analysis are described by \citet{pattle2021}.

\begin{figure}[h]
\gridline{\fig{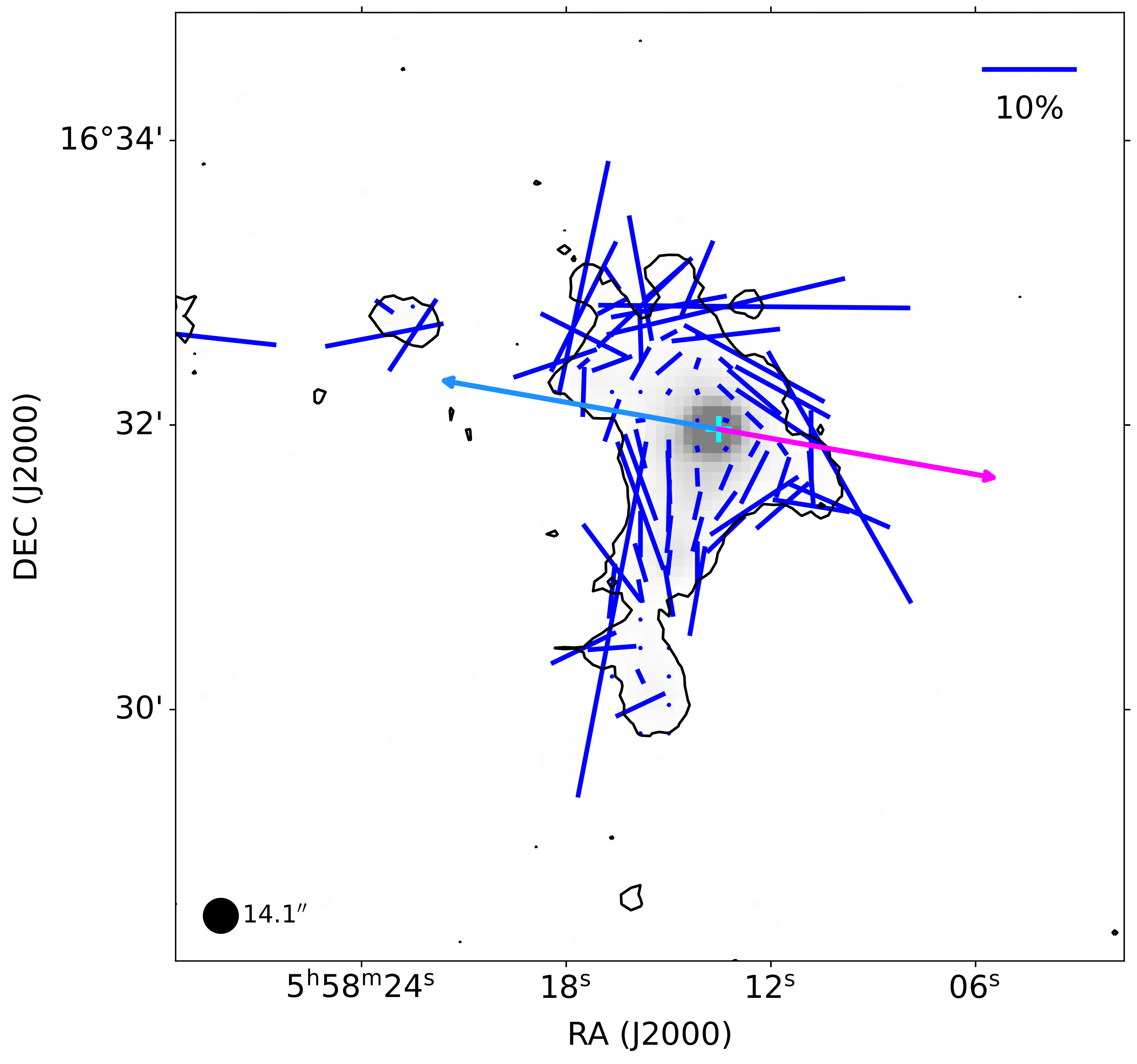}{0.45\textwidth}{}
              \fig{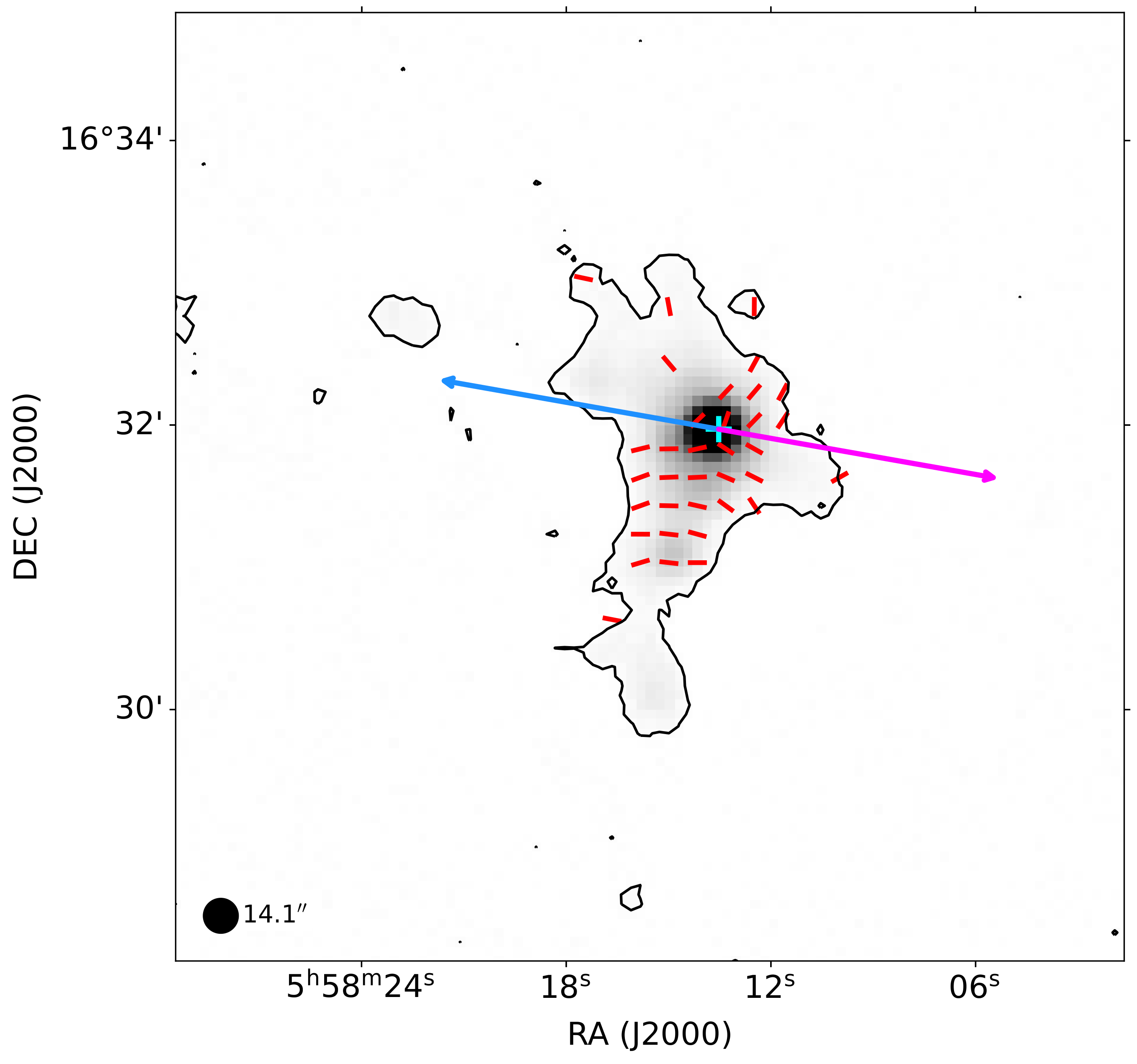}{0.45\textwidth}{}}
\caption{Polarization and magnetic-field vector maps at 850\,\(\mu\mathrm{m}\).
Left: 850\,\(\mu\mathrm{m}\) polarization-vector map; the grayscale shows the 850\,\(\mu\mathrm{m}\) continuum emission. The black contour marks the \(3\sigma\) level (\(\sigma = 0.75~\mathrm{mJy\,beam^{-1}}\)). Polarization vectors are plotted where \(I/\delta I \ge 10\), where \(I\) is the intensity and \(\delta I\) is the uncertainty in intensity; vector lengths scale with polarization fraction, and a 10\% reference vector is shown at upper right. Right: magnetic-field vectors obtained by rotating each 850\,\(\mu\mathrm{m}\) polarization vector by \(90^\circ\). Vectors are shown where \(I/\delta I \ge 10\) and \(P/\delta P \ge 3\), where \(P\) is the polarization fraction and \(\delta P\) is the uncertainty in polarization fraction. Blue and red arrows indicate the blue-shifted and red-shifted CO\,(1--0) outflow directions, respectively, as shown in \citet{shepherd1998}. The cyan cross in both panels marks the position of G192.16 at R.A. = $05^h58^m13.53\fs$, Dec. = $+16\degr31\arcmin58\farcs$3 (J2000), as defined by the VLA 1.3~cm continuum emission \citep{shepherd2004}. A filled circle at lower left in both panels denotes the beam size of 14.1\arcsec at JCMT 850\,\(\mu\mathrm{m}\).
}
\label{fig:Pol_BField850}
\end{figure}

\begin{figure}[h]
\gridline{\fig{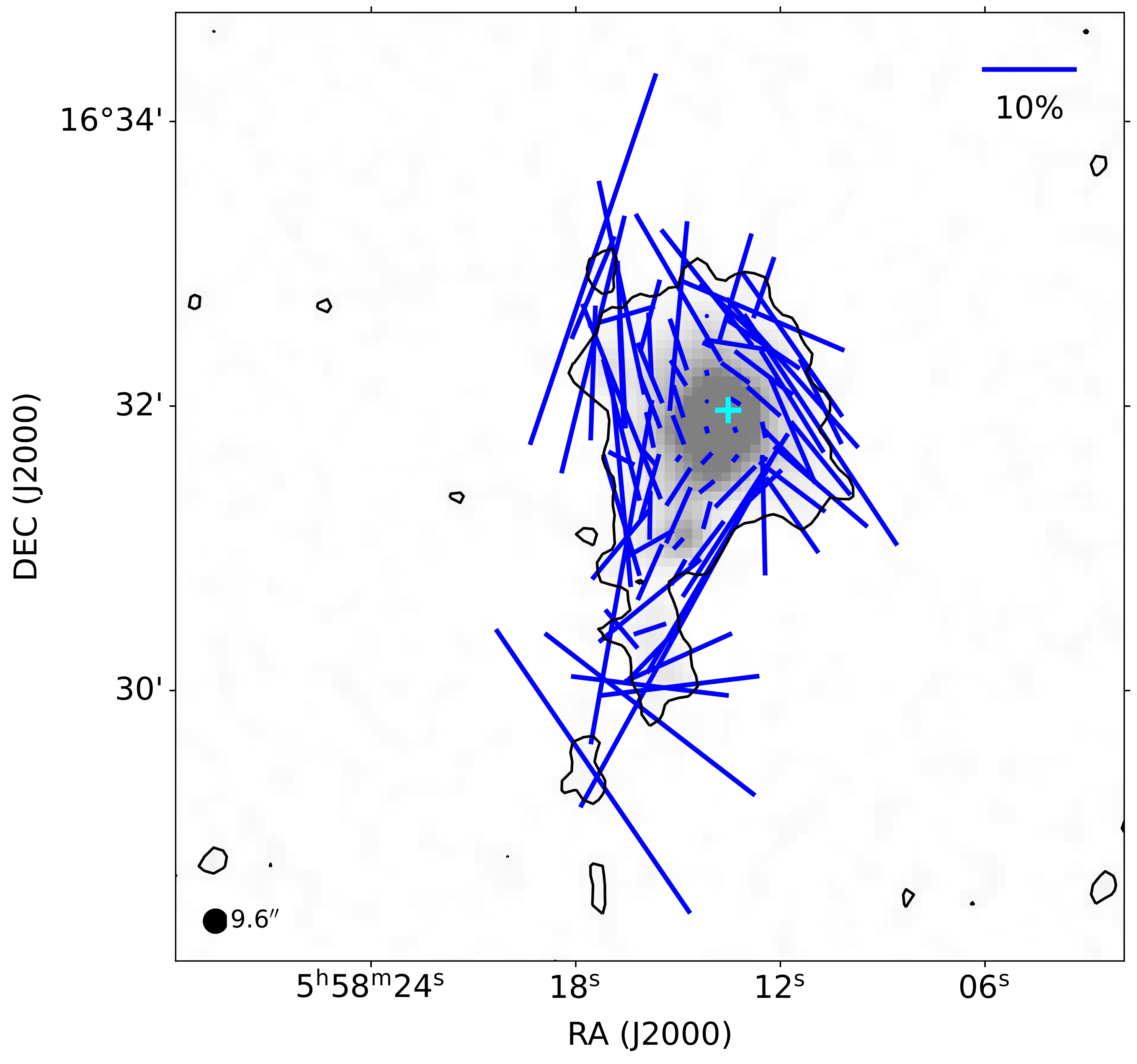}{0.45\textwidth}{}
              \fig{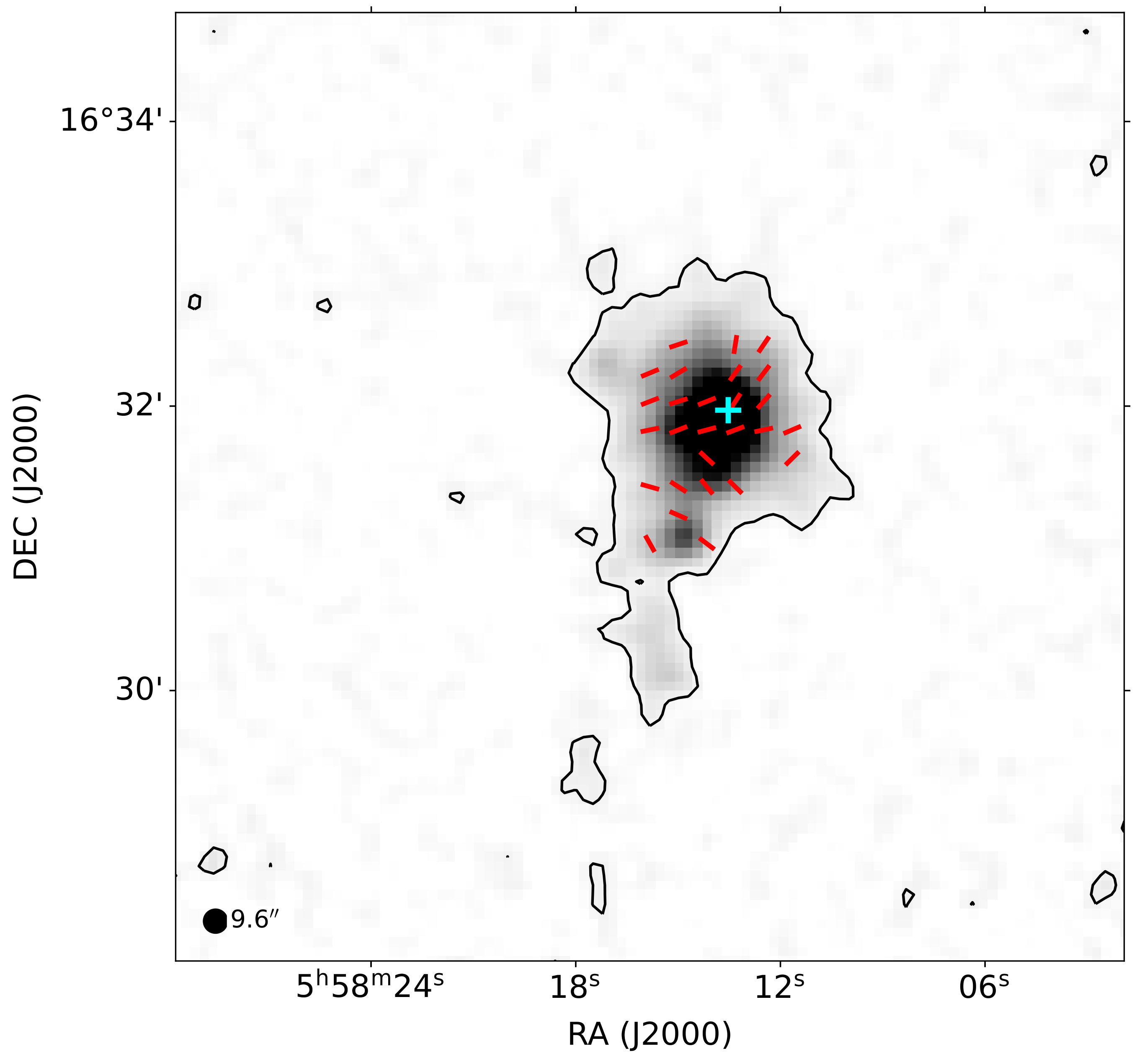}{0.45\textwidth}{}}
\caption{Polarization and magnetic-field vector maps at 450~$\mu$m. The left panel shows the 450~$\mu$m polarization vector map overlaid on the 450~$\mu$m continuum emission (grayscale). The black contour corresponds to the $3\sigma$ continuum level, where $\sigma = 4.33$~mJy~beam$^{-1}$. Polarization vectors satisfy the selection criterion $(I/\delta I) \geq 10$. The vector lengths are proportional to the polarization fraction, and the reference vector in the upper right indicates a polarization fraction of 10\%. The right panel presents the corresponding plane-of-sky magnetic-field map, obtained by rotating the polarization vectors by $90^\circ$. Magnetic-field vectors were selected using the criteria $(I/\delta I) \geq 50$ and $(P/\delta P) \geq 3$. The cross in both panels marks the position of G192.16. The filled circle in the lower left indicates the original JCMT beam size of $9\farcs6$ at 450~$\mu$m. For the polarization analysis, however, the 450~$\mu$m data were convolved to the angular resolution of the 850~$\mu$m observations before deriving the polarization fractions and position angles.
}
\label{fig:Pol_BField450}
\end{figure}

Figure~\ref{fig:Pol_BField850} presents the final 850~$\mu$m POL-2 polarization vector map (left panel) and the corresponding plane-of-sky magnetic-field map (right panel), obtained by rotating the polarization vectors by $90^\circ$. The vectors satisfy the selection criteria of $(I/\delta I) \geq 10$ and $(P/\delta P) \geq 3$. Figure~\ref{fig:Pol_BField450} shows the corresponding 450~$\mu$m polarization vector map (left panel), selected with $(I/\delta I) \geq 10$, and the magnetic-field map (right panel), constructed using the more stringent criteria of $(I/\delta I) \geq 50$ and $(P/\delta P) \geq 3$.

\begin{figure}[h]
\centering 
\includegraphics[scale=0.4]{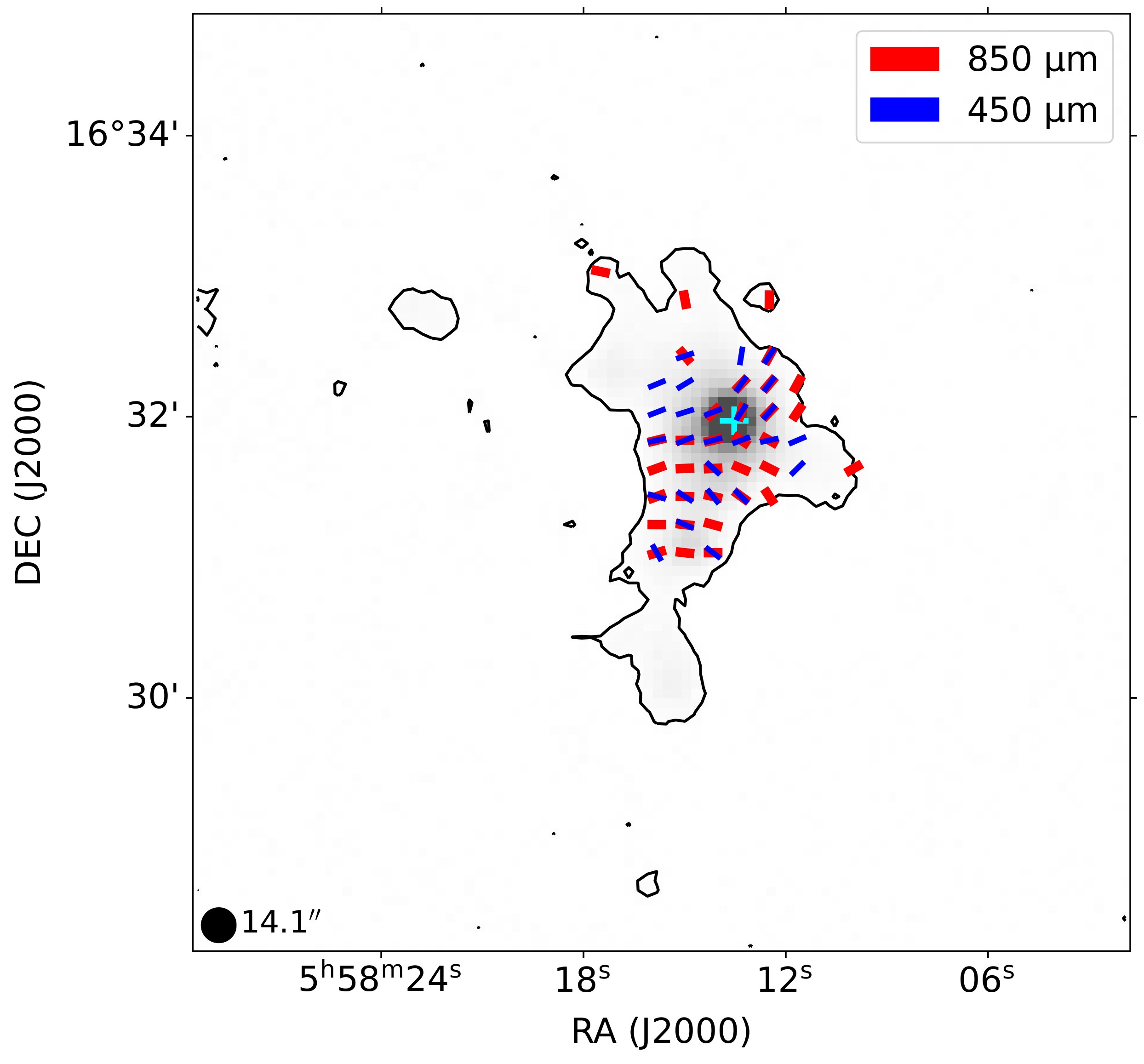}
\caption{Comparison of the plane-of-sky magnetic-field vectors inferred from the 450~$\mu$m (blue) and 850~$\mu$m (red) polarization observations toward G192.16. The grayscale image and black contours show the 850~$\mu$m continuum emission, as presented in Figure~\ref{fig:Pol_BField850}.
}
\label{fig:BField450850}
\end{figure}

Figure~\ref{fig:BField450850} compares the magnetic-field orientations inferred from the 450 and 850~$\mu$m polarization observations. Approximately one-third of the matched vectors are consistent to within an angular difference of $\Delta \sigma_\theta \leq 10^\circ$. These vectors are subsequently used for the polarization-spectrum analysis (Section~ \ref{sec:polarization}), while the remaining vectors may reflect genuine differences in the magnetic-field morphology arising from wavelength-dependent optical-depth effects and/or variations in the dust properties traced at the two wavelengths.

\subsection{JCMT HARP C$^{17}$O ($J=3$--2) data}

We retrieved archival C$^{17}$O ($J=3$--2) observations of G192.16 from the JCMT Science Archive. The data were obtained with the Heterodyne Array Receiver Program (HARP; \citealt{buckle2009}) as part of project M10BN06, targeting the C$^{17}$O ($J=3$--2) transition at a rest frequency of 337.06113~GHz. The observations were carried out on 2011 January 1 and processed using the standard JCMT ORAC--DR pipeline, which performs spectral calibration, automatic baseline subtraction, quality assessment, rejection of bad spectra, and regridding of the calibrated spectra into a three-dimensional data cube  \citep{jenness2015}. The science-ready data products were generated on 2015 February 28.

The final data cube covers a field of approximately $2\arcmin \times 2\arcmin$, centered at R.A. = $05^{\rm h}58^{\rm m}13\fs9$, Decl. = $+16^\circ32\arcmin00\arcsec$ (J2000), with a spatial pixel size of $7\farcs5$. The cube consists of $16 \times 16$ spatial pixels and 3596 spectral channels. The spectral axis is defined in the Local Standard of Rest Kinematic (LSRK) frame and spans velocities from $-92.4$ to $+102.8~{\rm km~s^{-1}}$, corresponding to a frequency range of 336.946--337.165~GHz. The native velocity resolution is $\sim$0.054~km~s$^{-1}$. For the analysis presented here, the spectra were binned to a velocity resolution of $\sim$0.16~km~s$^{-1}$ to improve the signal-to-noise ratio.

\begin{figure}[t]
\centering 
\includegraphics[scale=0.8]{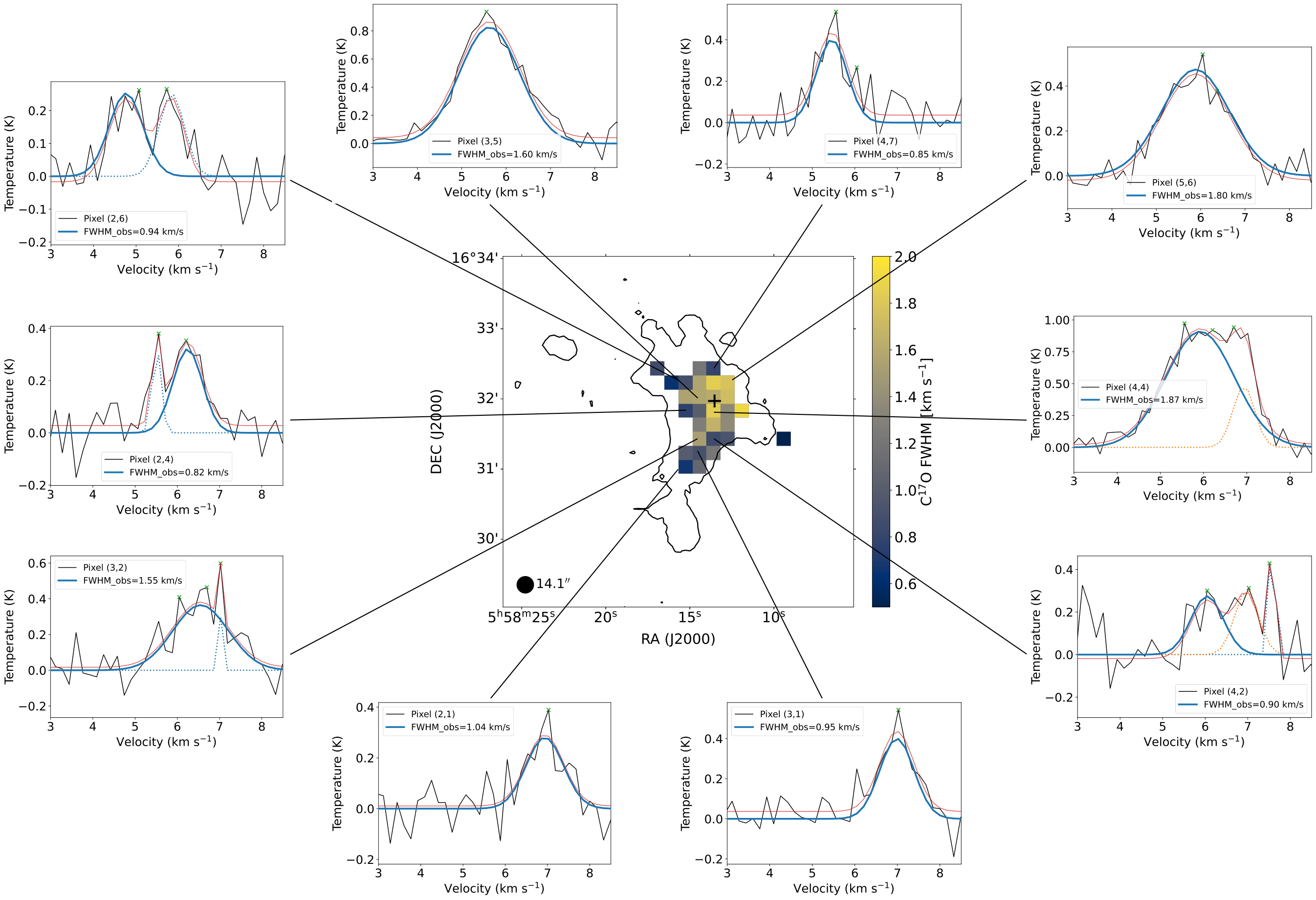} 
\caption{This figure shows examples of how we extracted the velocity component from the C$^{17}$O~(3--2) molecular line emission at ten different locations. We fit multiple Gaussian profiles, with number of components ranging from 1 to 4, to each spectral line and then extract the strongest line profile (blue line). The non-thermal velocity line-width is calculated from this extracted line-width after accounting for the thermal velocity component at a temperature of 36~K.
}
\label{fig:B_CO}
\end{figure}

The C$^{17}$O data were used to derive the gas velocity dispersion. Figure~\ref{fig:B_CO} presents representative C$^{17}$O ($J$=3--2) spectra extracted from ten different pixels. Depending on the complexity of the line profile, each spectrum was fitted with one to four Gaussian components. From the fitted components, we selected the strongest one with a peak intensity exceeding 0.25~K ($3\sigma$). Components with FWHM line widths narrower than 0.3~km~s$^{-1}$ were discarded, as they are below the reliable detection limit imposed by the adopted velocity resolution. In addition, each accepted component was required to span at least two consecutive spectral channels to ensure a robust detection.

The C$^{17}$O ($J$=3--2) transition exhibits hyperfine structure owing to the non-zero nuclear spin ($I=5/2$) of $^{17}$O. However, the hyperfine components are not resolved in our data and are expected to be blended within the observed line profile. The typical measured FWHM of $\sim$1.2~km~s$^{-1}$ is narrower than the linewidths previously reported toward G192.16 from NH$_3$~(1,1) ($\sim$2.2~km~s$^{-1}$) and HCO$^+$~(1--0) ($\sim$3.4~km~s$^{-1}$; \citealt{schreyer1996}). This suggests that the C$^{17}$O linewidths are not dominated by unresolved hyperfine broadening, but primarily trace the intrinsic dense-gas kinematics. We therefore fit the C$^{17}$O spectra with Gaussian components to estimate the non-thermal velocity dispersion, while noting that the derived linewidths may represent slight upper limits to the intrinsic kinematic linewidths.

\section{Results} \label{sec:result}

\subsection{Magnetic field strength using the DCF method} \label{sec:Bfield_strength}
Determining the magnetic-field strength is essential for assessing the dynamical role of magnetic fields in star formation, particularly their importance relative to turbulence and gravity. We estimate the plane-of-sky magnetic-field strength ($B_{\rm pos}$) from the 850~$\mu$m polarization observations using the modified Davis--Chandrasekhar--Fermi (DCF) method \citep{davis1951,chandrasekhar1953}, following the formulation of \citet{crutcher2004}:

\begin{equation}
B_{\rm pos}
=
Q\sqrt{4\pi\rho}\,
\frac{\sigma_{\rm NT}}{\sigma_\theta}
\approx
9.3\,
\frac{\sqrt{n({\rm H}_2)}\,\Delta v_{\rm NT}}
{\sigma_\theta}
~\mu{\rm G},
\label{eqn:CF}
\end{equation}

where $n({\rm H}_2)$ is the molecular hydrogen volume density in cm$^{-3}$, and $\rho=\mu m_{\rm H}n({\rm H}_2)$ is the mass density in g~cm$^{-3}$, with $\mu=2.86$ representing the mean molecular weight per hydrogen molecule \citep{kirk2013}. The quantity $\sigma_{\rm NT}$ is the non-thermal velocity dispersion in km~s$^{-1}$, and $\Delta v_{\rm NT}=\sigma_{\rm NT}\sqrt{8\ln 2}$ is the corresponding non-thermal FWHM linewidth in km~s$^{-1}$. The parameter $\sigma_\theta$ is the polarization angle dispersion in degrees.

We adopt a correction factor of $Q = 0.5$, following \citet{ostriker2001}. This factor is a theoretical correction derived from three-dimensional magnetohydrodynamic (MHD) simulations to account for the effects of line-of-sight integration, sub-beam averaging, and inhomogeneous cloud structure, rather than an empirical constant. A key physical limitation of this factor is that it is strictly applicable only to the strong-field (sub-Alfv\'enic) regime, where the fluctuating magnetic field component is smaller than the mean field strength ($\delta B < B_0$, or $\delta B^2 / B_0^2 < 1$), corresponding to small polarization-angle dispersions ($\sigma_\theta \lesssim 25^\circ$; \citealt{ostriker2001}). When turbulent fluctuations become comparable to or exceed the mean field strength ($\delta B \gtrsim B_0$, or $\sigma_\theta > 25^\circ$), the correlation between the ordered field and polarization angle breaks down, and the approximation fails. For a comprehensive review of recent developments and calibrations of the $Q$ factor and DCF variants across different physical environments, we refer the reader to Section 2.3.2 of \citet{pattle2023}.

However, the conventional DCF method (e.g., \citealt{crutcher2004}), when applied globally across an entire cloud, is subject to two well-known systematic limitations. First, smoothly varying large-scale magnetic-field curvature can artificially broaden the measured polarization-angle dispersion, leading to an underestimate of the field strength. Second, unresolved turbulent fluctuations within the telescope beam and along the line of sight are averaged out, which suppresses the observed angular dispersion and tends to overestimate the field strength \citep{houde2009}. 

To mitigate the first limitation, we adopt a local sliding-box DCF approach based on the \textquotedblleft unsharp masking\textquotedblright\ technique of \citet{pattle2017}, using a moving-box framework similar to that of \citet{hwang2021}. Unlike the conventional global DCF method, this approach evaluates the angular dispersion relative to the local mean magnetic-field orientation, thereby reducing contamination from smoothly varying large-scale field structures. Our approach is conceptually similar to the angular dispersion function (ADF) method of \citet{hildebrand2009}, which separates turbulent angular fluctuations from variations in the ordered magnetic-field component by examining the angular dispersion as a function of spatial separation.

However, the second limitation remains, as our sliding-box method does not explicitly correct for the suppression of angular dispersion caused by beam smoothing and line-of-sight integration \citep{houde2009}. Although the adopted $Q=0.5$ provides an approximate statistical calibration, it does not fully account for these observational effects. Consequently, the derived $B_{\rm pos}$ values should be regarded as local estimates subject to systematic uncertainties associated with unresolved turbulent fluctuations and line-of-sight averaging.

The local magnetic-field angle dispersion is estimated using a two-step moving-box procedure. Only polarization measurements satisfying $I/\delta I\geq10$ and $P/\delta P\geq3$ are included in the analysis. We adopt a $3\times3$ pixel moving box, corresponding to $36\arcsec\times36\arcsec$ with a pixel size of $12\arcsec\times12\arcsec$. Although the moving-box framework is similar to that of \citet{hwang2021}, our procedure for calculating the local angular dispersion differs, as described below.

In the first step, for each pixel, we calculate the mean Stokes parameters, $\langle Q\rangle$ and $\langle U\rangle$, from the valid pixels within the centered $3\times3$ box. The corresponding local mean polarization angle is calculated as $\bar{\theta}=\frac{1}{2}\operatorname{atan2}(\langle U\rangle / \langle Q\rangle)$. The local angular difference, $\Delta\theta_i$, is then determined by comparing the polarization orientation at each pixel with the local mean orientation, accounting for the $180^\circ$ ambiguity of polarization angles. The box is shifted by one pixel at a time across the map, producing a spatial distribution of local angular differences.

\begin{figure}[h]
\centering 
\gridline{\fig{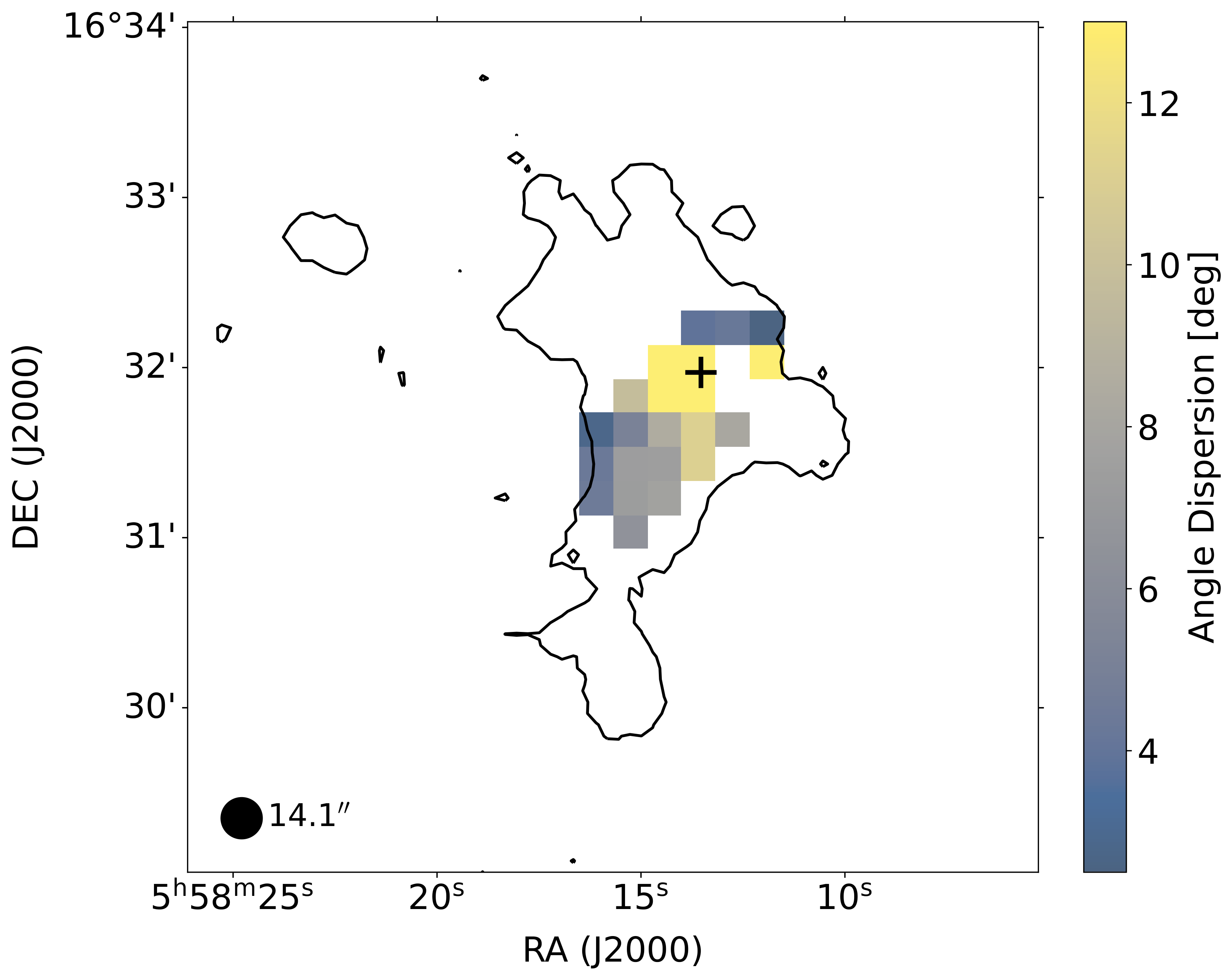}{0.45\textwidth}{(a) Angle dispersion distribution map in units of degree}
          \fig{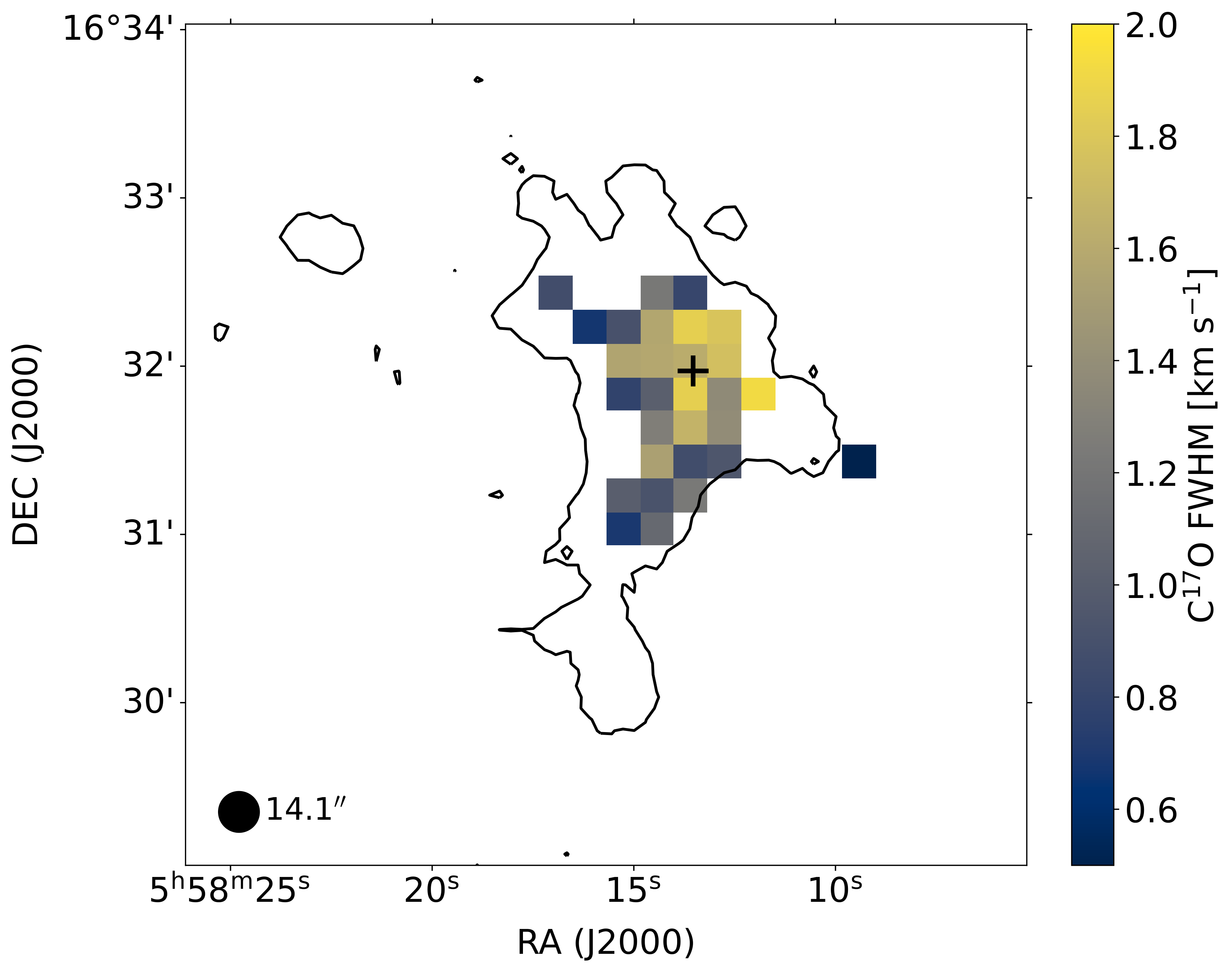}{0.45\textwidth}{(b) FWHM non-thermal velocity distribution in units of km~s$^{-1}$ }}
\gridline{\fig{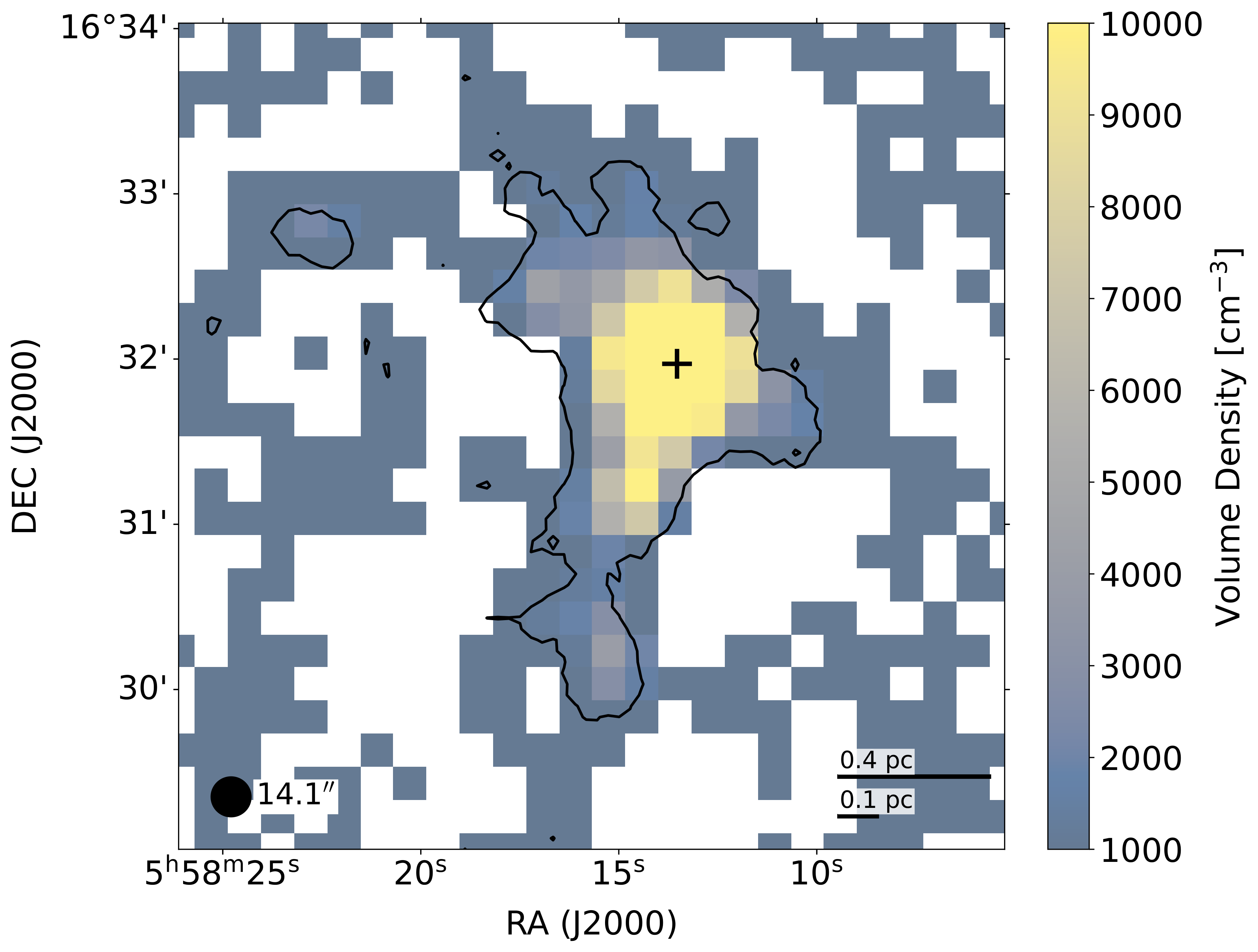}{0.465\textwidth}{(c) Volume density distribution map in units of cm$^{-3}$}
          \fig{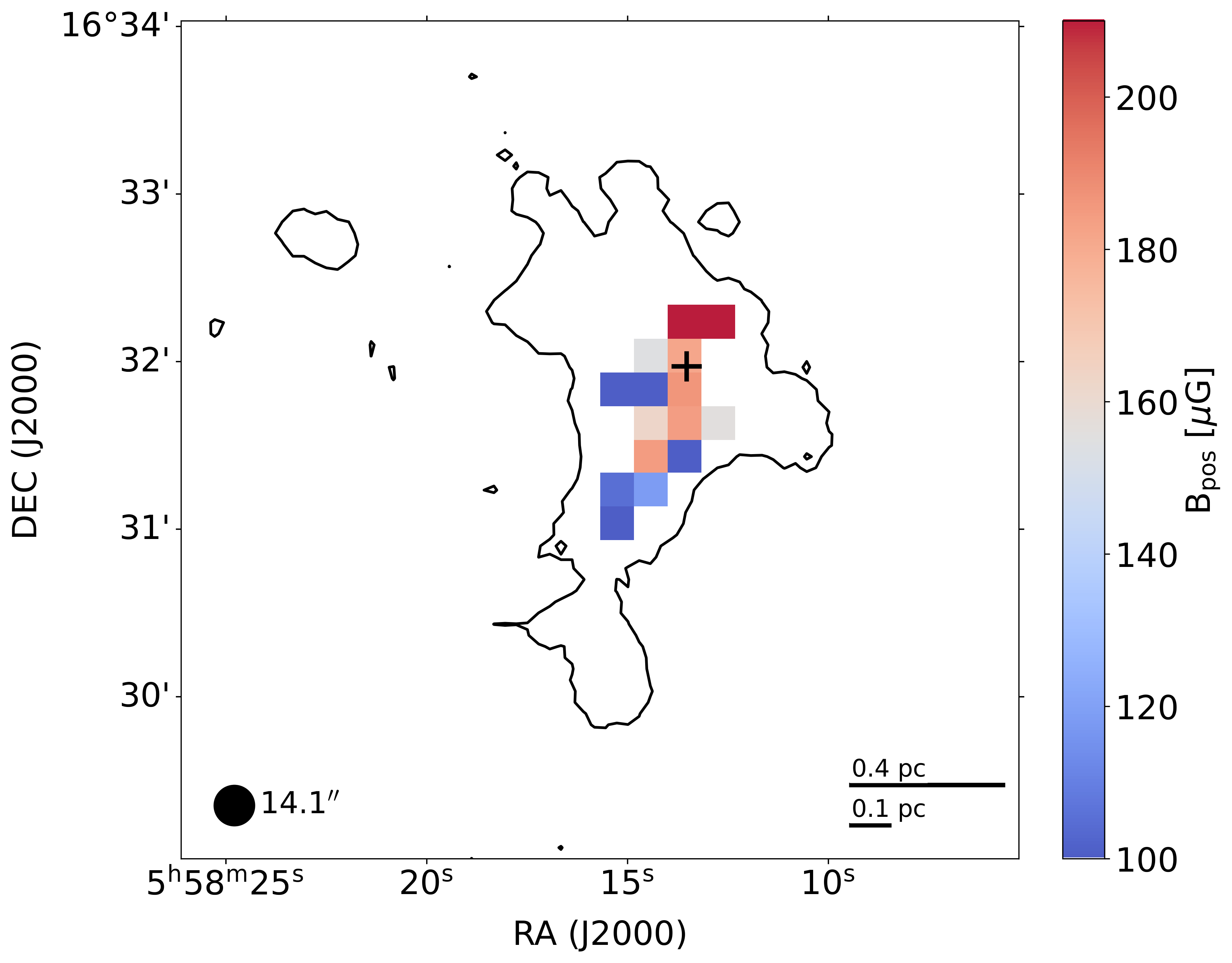}{0.45\textwidth}{(d) Magnetic-field strength (B$_{\rm pos}$) in units of $\mu$G}}
\caption{(a) Polarization angle dispersion map, \(\sigma_\theta\) (deg), derived from the 850~\(\mu\mathrm{m}\) polarization data. The black contour denotes the \(3\sigma\) level of the 850~\(\mu\mathrm{m}\) continuum emission, where \(\sigma=0.75~\mathrm{mJy\,beam^{-1}}\).
(b) Non-thermal FWHM line-width map, \(\Delta v_{\rm NT}\) (\(\mathrm{km\,s^{-1}}\)), derived from the C\(^{17}\)O\,(3--2) emission.
(c) Molecular hydrogen volume density map, \(n(\mathrm{H}_2)\) (\(\mathrm{cm^{-3}}\)), inferred from the 850~\(\mu\mathrm{m}\) continuum assuming a dust temperature of \(40.5~\mathrm{K}\).
(d) Plane-of-sky magnetic-field strength map, \(B_{\rm pos}\) (\(\mu\mathrm{G}\)), estimated using the Davis--Chandrasekhar--Fermi method. The cross in each panel marks the position of G192.16.
}
\label{fig:DCF}
\end{figure}

In the second step, the local magnetic-field angle dispersion is calculated from the angular-difference map. For each pixel, we select a centered $3\times3$ pixel box and calculate the standard deviation of the available $\Delta\theta$ values within the box. The angle dispersion assigned to the central pixel is defined as

\begin{equation}
\sigma_{\theta}^{2}
=
\frac{1}{N}
\sum_{i=1}^{N}
\left(
\Delta\theta_i-\overline{\Delta\theta}
\right)^2,
\label{eqn:std}
\end{equation}

where $\Delta\theta_i$ is the angular difference at the $i^{\rm th}$ $12\arcsec\times12\arcsec$ pixel, $\overline{\Delta\theta}$ is the mean angular difference within the box, and $N$ is the number of valid pixels. We require at least five valid pixels within each box, giving $5\leq N\leq9$. The box is again shifted by one pixel at a time across the available region to construct the angle-dispersion map. The resulting distribution is shown in Figure~\ref{fig:DCF}(a), with a mean of $10.5^\circ$, a median of $7.6^\circ$, and a median absolute deviation (MAD) of $3.3^\circ$.

\begin{figure}[t]
\centering 
\includegraphics[scale=0.3]{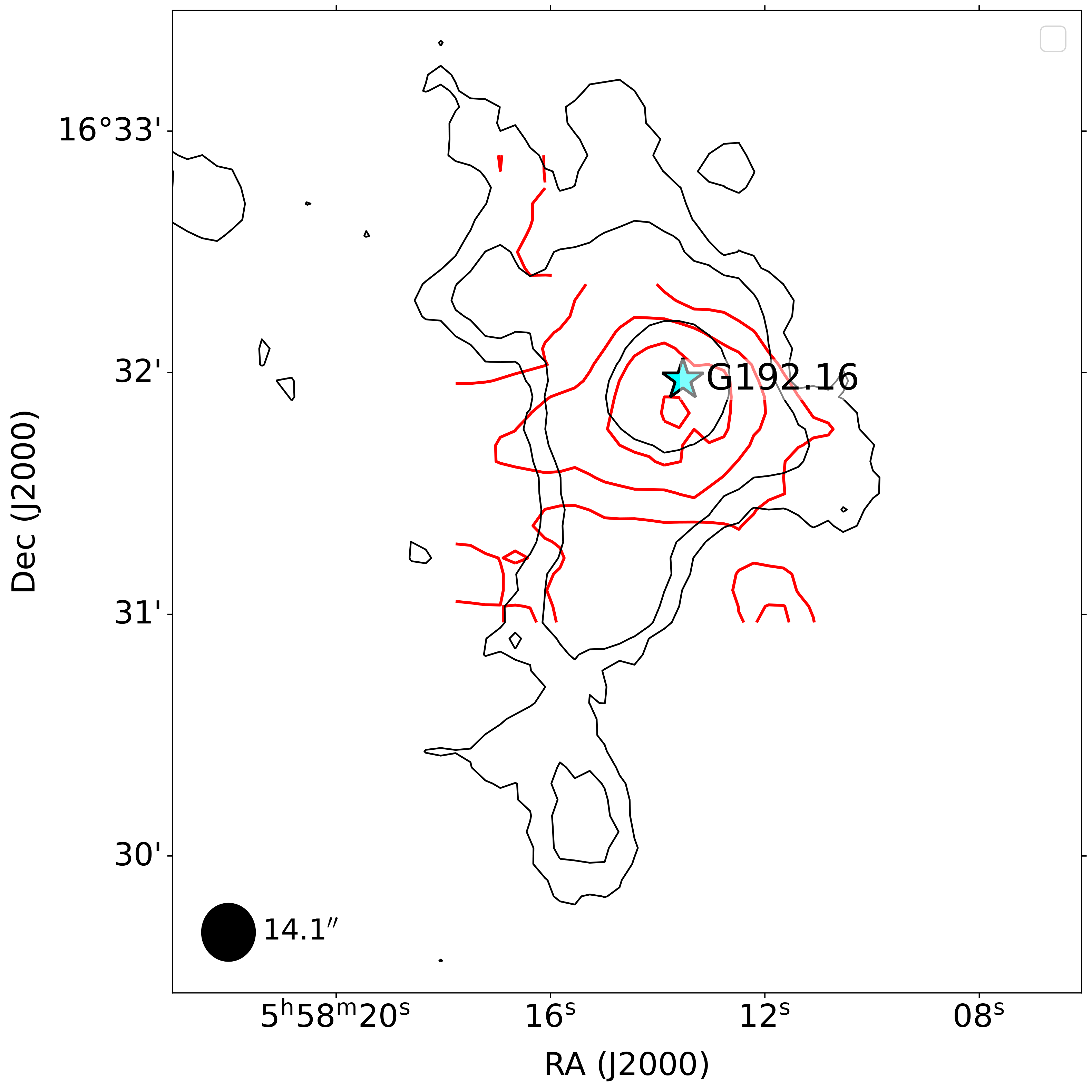}
\caption{The C$^{17}$O~(3--2) integrated-intensity contours (red; levels of 0.56, 0.86, and 1.40~K~km~s$^{-1}$, corresponding to the 60\%, 85\%, and 95\%, respectively) are overlaid on the 850~$\mu$m dust continuum contours (black; levels of 11, 41, and 334~mJy~beam$^{-1}$, corresponding to the 85\%, 95\%, and 99.7\%, respectively). The close spatial correspondence between the C$^{17}$O emission and the dust continuum indicates that the C$^{17}$O~(3--2) line effectively traces the dense gas associated with the dust-emitting structures.
}
\label{fig:C17O_Cont}
\end{figure}

The non-thermal velocity dispersion, derived from the velocity dispersion of the C$^{17}$O~(3--2) molecular line at 337.06~GHz observed with HARP, is presented in Figure\ref{fig:DCF}(b). We adopt the C$^{17}$O~(3--2) line to trace the non-thermal velocity dispersion in this star-forming region. The integrated intensity map of C$^{17}$O~(3--2) exhibits a strong spatial correlation with the continuum emission (Figure~\ref{fig:C17O_Cont}), indicating that the molecular line emission originates from gas closely associated with the dust structures. Moreover, the C$^{17}$O~(3--2) transition has a critical density of approximately $10^4$--$10^5$~cm$^{-3}$, making it a reliable tracer of dense gas kinematics. 

\begin{figure}[t]
\centering 
\includegraphics[scale=0.3]{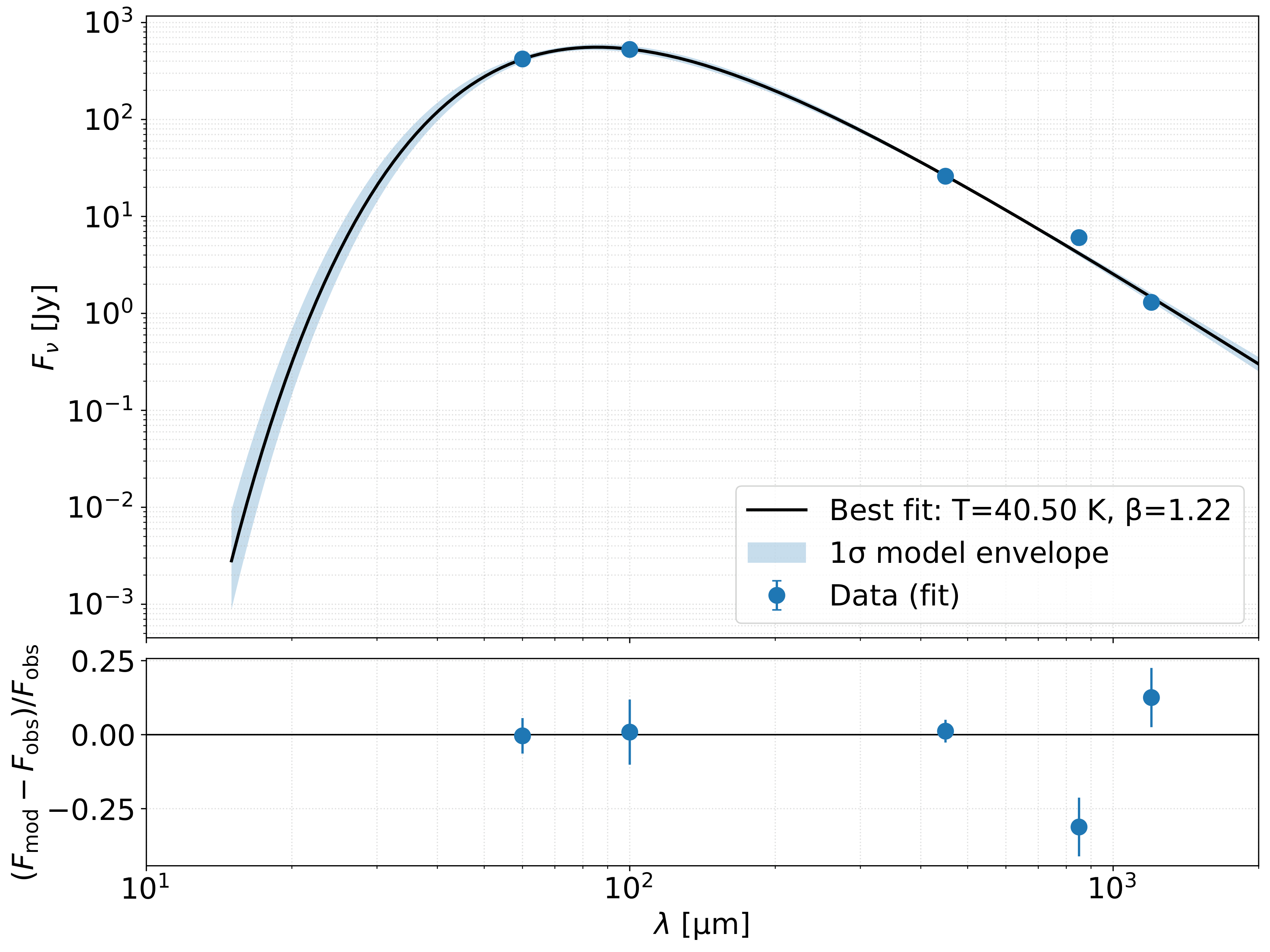}
\caption{Spectral energy distribution (SED) of G192.16 and the best-fitting single-temperature modified blackbody (solid curve). The blue points with error bars represent the \textit{IRAS} 60 and 100~$\mu$m, SCUBA 450~$\mu$m, JCMT/POL-2 850~$\mu$m, and IRAM 30-m/MAMBO 1.2~mm flux measurements used in the fit. The best-fit parameters are $T_{\rm d}=40.5$~K and $\beta=1.22$.}
\label{fig:SED}
\end{figure}

We first constrained the dust temperature by fitting the far-infrared to millimeter spectral energy distribution (SED) with a single-temperature modified blackbody,

\begin{equation}
F_\nu = S\,\nu^\beta B_\nu(T_{\rm d}),
\end{equation}
where $F_\nu$ is the observed flux density, $S$ is a normalization constant, $\beta$ is the dust emissivity spectral index, and $B_\nu(T_{\rm d})$ is the Planck function,

\begin{equation}
B_\nu(T_{\rm d})
=
\frac{2h\nu^3}{c^2}
\left[\exp\!\left(\frac{h\nu}{kT_{\rm d}}\right)-1\right]^{-1}.
\end{equation}
The parameters $T_{\rm d}$ and $\beta$ were determined by minimizing the $\chi^2$ statistic over a two-dimensional $(T_{\rm d},\beta)$ parameter grid,

\begin{equation}
\chi^2 =
\sum_i
\left[
\frac{F_{{\rm mod},i}-F_{{\rm obs},i}}
{\sigma_i}
\right]^2,
\end{equation}
where $F_{{\rm obs},i}$ and $\sigma_i$ are the observed flux density and its uncertainty, respectively, and $F_{{\rm mod},i}=S\nu_i^\beta B_{\nu_i}(T_{\rm d})$ is the model flux density. For each $(T_{\rm d},\beta)$ pair, the normalization $S$ was determined analytically using weighted least squares. The fractional residuals shown in the lower panel of Figure~\ref{fig:SED} are defined as

\begin{equation}
R_i =
\frac{F_{{\rm mod},i}-F_{{\rm obs},i}}
{F_{{\rm obs},i}}.
\end{equation}

The SED fit includes \textit{IRAS} measurements at $60\,\mu$m (421~Jy; 6\% uncertainty) and $100\,\mu$m (528~Jy; 11\%), the SCUBA $450\,\mu$m flux ($26.0\pm1.0$~Jy; \citealt{williams2004}), the IRAM 30-m/MAMBO $1.2\,\mathrm{mm}$ flux (1.30~Jy; 10\%; \citealt{beuther2002,sridharan2002}), together with our JCMT/POL-2 measurement at $850\,\mu$m (6.05~Jy; 10\%). Our $850\,\mu$m measurement is in excellent agreement with the SCUBA value of $6.1\pm0.2$~Jy reported by \citet{williams2004}.

The best-fitting SED yields a dust temperature of $T_{\rm d}=40.5$~K and a dust emissivity spectral index of $\beta=1.22$ (Figure~\ref{fig:SED}). We note that the \textit{IRAS} $60\,\mu$m band may include emission from transiently heated very small grains (VSGs) and warmer dust components that are not well described by a single-temperature modified blackbody. To assess the impact of this potential contamination, we repeated the fit using only data at wavelengths $\lambda \geq 100\,\mu$m. The resulting best-fit parameters, $T_{\rm d}=40.5$~K and $\beta=1.22$, are nearly identical to those obtained from the full dataset. This demonstrates that the inclusion of the $60\,\mu$m flux has a negligible effect on the derived dust temperature and emissivity index, indicating that the inferred dust properties are representative of the bulk dust component.

For C$^{17}$O, the observed one-dimensional velocity dispersion is denoted by $\sigma_{\mathrm{obs}}$, while the corresponding thermal velocity dispersion is
\(\sigma_{\mathrm{th}}=\sqrt{k_{\mathrm B}T/m_{\mathrm{C^{17}O}}}=0.10~\mathrm{km\,s^{-1}}\), where $k_{\mathrm B}$ is the Boltzmann constant and $m_{\mathrm{C^{17}O}}$ is the mass of a C$^{17}$O molecule. The non-thermal velocity dispersion is then obtained by subtracting the thermal contribution in quadrature,

\[
\sigma_{\mathrm{NT}}
=
\sqrt{\sigma_{\mathrm{obs}}^{2}-\sigma_{\mathrm{th}}^{2}}.
\]
Figure~\ref{fig:DCF}(b) presents the resulting non-thermal FWHM ($\Delta v_{\mathrm{NT}}=\sigma_{\mathrm{NT}}\sqrt{8\ln2}$), which has a mean of $1.24~\mathrm{km\,s^{-1}}$, a median of $1.23~\mathrm{km\,s^{-1}}$, and a MAD of $0.35~\mathrm{km\,s^{-1}}$.

The molecular hydrogen volume density map, \(n(\mathrm{H}_2)\), is shown in Figure~\ref{fig:DCF}(c) in units of cm\(^{-3}\). It is derived from the 850~\(\mu\)m continuum emission assuming a dust temperature of \(40.5~\mathrm{K}\), a dust opacity of \(\kappa_{850\,\mu{\rm m}}=0.017~\mathrm{cm^2\,g^{-1}}\) (including a gas-to-dust ratio of 100; \citealt{ossenkopf1994}), and a uniform-density slab. The line-of-sight depth was estimated by fitting a single two-dimensional Gaussian to the central region of the 850~\(\mu\)m intensity map sampled at \(4^{\prime\prime}\) pixels. The observed FWHM of \(18\farcs4\times18\farcs0\) indicates a nearly circular profile. After deconvolving the \(14\farcs1\) beam in quadrature,
\[
{\rm FWHM}_{\rm int}=\sqrt{{\rm FWHM}_{\rm obs}^{2}-{\rm FWHM}_{\rm beam}^{2}},
\]
we obtain a mean intrinsic FWHM of \(11\farcs6\), corresponding to a physical scale of \(\sim0.09\)~pc at a distance of 1.52~kpc. This value is adopted as the characteristic line-of-sight depth for converting column density to volume density.

Within the \(3\sigma\) contour, the volume density distribution has a mean density of \(7.53\times10^{3}~\mathrm{cm^{-3}}\), a median of \(2.33\times10^{3}~\mathrm{cm^{-3}}\), and a MAD of \(1.57\times10^{3}~\mathrm{cm^{-3}}\). The corresponding column density distribution has a mean of \(1.99\times10^{21}~\mathrm{cm^{-2}}\), a median of \(6.14\times10^{20}~\mathrm{cm^{-2}}\), and a MAD of \(4.15\times10^{20}~\mathrm{cm^{-2}}\). The total gas mass enclosed within the \(3\sigma\) column-density contour is approximately \(32~M_\odot\). 

Using the derived volume density together with the non-thermal velocity dispersion and polarization angle dispersion, we calculate the plane-of-sky magnetic-field strength, \(B_{\rm pos}\), with the DCF method (Figure~\ref{fig:DCF}(d)). The resulting field-strength distribution has a mean of \(215~\mu\mathrm{G}\), a median of \(156~\mu\mathrm{G}\), and a MAD of \(37~\mu\mathrm{G}\). Within the central \(\sim0.4\)~pc region, \(B_{\rm pos}\) varies substantially, ranging from approximately 63 to 894~\(\mu\mathrm{G}\).

\begin{deluxetable}{lcc}
\tablecaption{Parameters used for the DCF plane-of-sky magnetic-field estimate\label{tab:dcf_params}}
\tablehead{
\colhead{Parameter} &
\colhead{Median value} &
\colhead{Map MAD ($\sigma_{\rm map}$)}
}
\startdata
Polarization angle dispersion, $\sigma_\theta$   
    & $7.6^\circ$     
    & $3.3^\circ$ \\
Non-thermal FWHM line width, $\Delta v_{\rm NT}$
    & $1.23~\mathrm{km\,s^{-1}}$
    & $0.35~\mathrm{km\,s^{-1}}$ \\
Volume density, $n(\mathrm{H}_2)$
    & $2.3\times10^{3}~\mathrm{cm^{-3}}$
    & $1.6\times10^{3}~\mathrm{cm^{-3}}$ \\
Column density, $N(\mathrm{H}_2)$
    & $6.1\times10^{20}~\mathrm{cm^{-2}}$
    & $4.2\times10^{20}~\mathrm{cm^{-2}}$ \\
Plane-of-sky magnetic-field strength, $B_{\mathrm{pos}}$
    & $156\mu\mathrm{G}$
    & $37~\mu\mathrm{G}$ \\
Mass-to-flux ratio in units of the critical value, $\lambda$
    & 0.15
    & 0.05 \\
Alfv\'en Mach number, $\mathcal{M}_{\rm A}$ 
    & 0.41
    & 0.12 \\
\enddata
\tablecomments{The listed median absolute deviations (MADs), $\sigma_{\rm map}$, quantify the spatial variations across the corresponding maps and do not represent measurement uncertainties.}
\end{deluxetable}

\subsection{Dynamical Properties of Magnetic Fields, Turbulence, and Gravity}  \label{sec:dynamical_property}

Using the magnetic-field strength map, we assess the relative roles of magnetic fields, gravity, and turbulence on these spatial scales. 
To this end, we quantify the degree of magnetization using two commonly adopted dimensionless diagnostics.
First, the
mass-to-flux ratio in units of the critical value \citep{nakano1978} is
\begin{equation}
\lambda \;=\; 7.6\times10^{-21}\;
\frac{N(\mathrm{H}_2)}{\mathrm{cm^{-2}}}\,
\left[\frac{B_{\rm tot}}{\mu\mathrm{G}}\right]^{-1},
\qquad
B_{\rm tot}\;\approx\;\frac{4}{\pi}\,B_{\rm pos},
\label{eq:lambda}
\end{equation}
where \(N(\mathrm{H}_2)\) is the column density and \(B_{\rm tot}\) is the total magnetic field. 

Values of $\lambda>1$ indicate magnetically supercritical conditions, in which self-gravity exceeds the support provided by the magnetic field and gravitational collapse can occur. Conversely, $\lambda<1$ indicates magnetically subcritical conditions, in which the magnetic field is sufficiently strong to resist gravitational collapse.

Second, the Alfv\'en Mach number measures the ratio of the nonthermal velocity dispersion to the Alfv\'en speed,
\begin{equation}
\mathcal{M}_{\rm A}
=
\frac{\sigma_{\rm NT}}{v_{\rm A}},
\qquad
v_{\rm A}
=
\frac{B_{\rm tot}}
{\sqrt{4\pi\mu m_{\rm H}n(\mathrm{H}_2)}},
\label{eq:MA}
\end{equation}
where $v_{\rm A}$ is the Alfv\'en speed. Since $B_{\rm pos}$ is estimated using the DCF method and we adopt $B_{\rm tot}=(4/\pi)B_{\rm pos}$, Equation~(\ref{eq:MA}) can therefore be expressed as
\begin{equation}
\mathcal{M}_{\rm A}
=
\frac{\pi}{4Q}\sigma_\theta,
\label{eq:MA_DCF}
\end{equation}
where $\sigma_\theta$ is the magnetic-field angle dispersion in radians and $Q$ is the DCF correction factor. Thus, for a fixed $Q$, the derived $\mathcal{M}_{\rm A}$ depends only on the magnetic-field angle dispersion.

Values of $\mathcal{M}_{\rm A}>1$ indicate super-Alfv\'enic conditions, in which the turbulent velocity exceeds the Alfv\'en speed and turbulent motions dominate over the magnetic field. Conversely, $\mathcal{M}_{\rm A}<1$ indicates sub-Alfv\'enic conditions, in which the turbulent velocity is smaller than the Alfv\'en speed and the magnetic field plays a dynamically important role.

\begin{figure}[t]
\centering 
\includegraphics[scale=0.3]{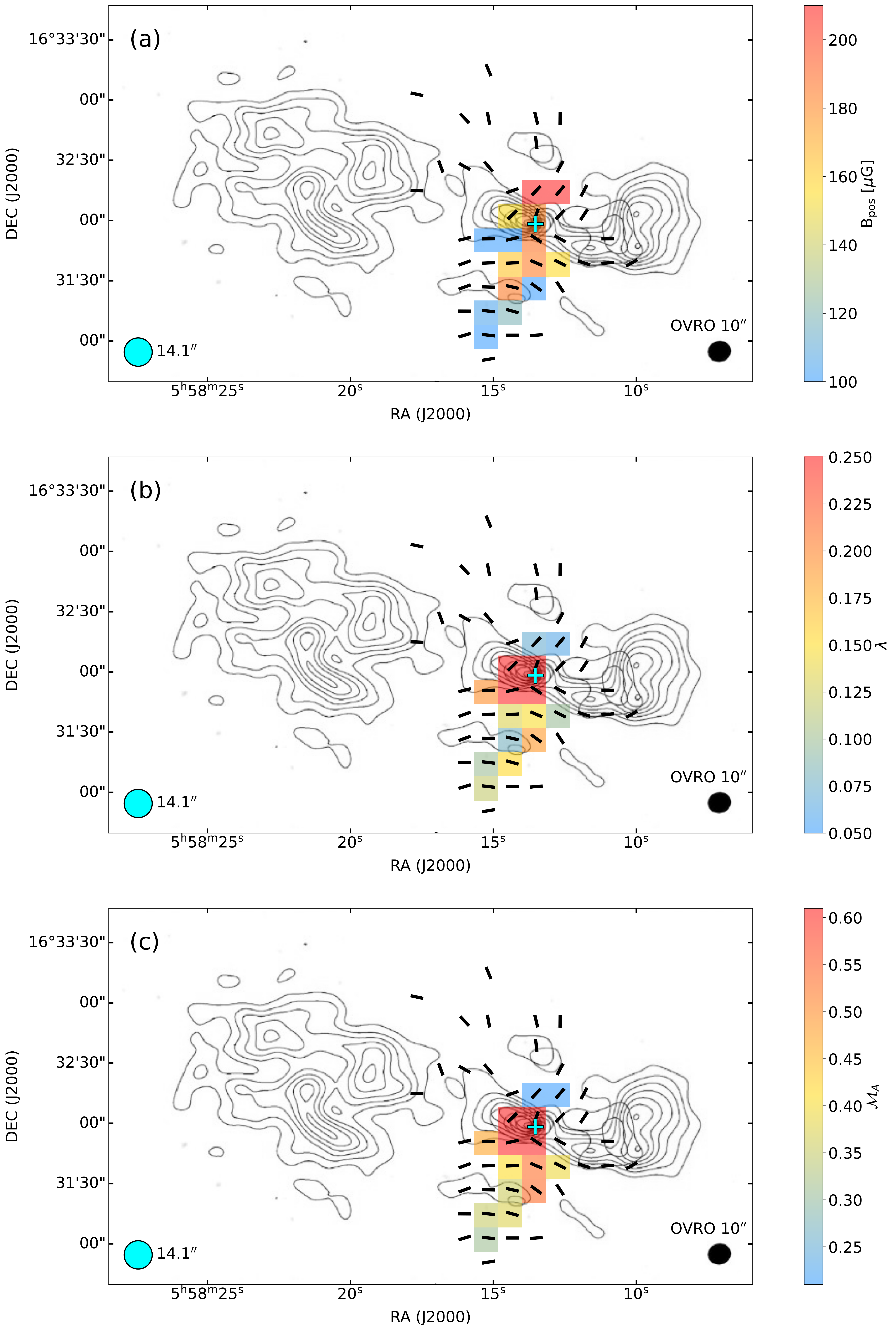}
\caption{
(a) Plane-of-sky magnetic-field strength, $B_{\rm pos}$ (color scale), overlaid with the Owens Valley Radio Observatory (OVRO) CO\,(1--0) integrated intensity (black contours) and plane-of-sky magnetic-field orientations (black line segments). The magnetic-field vectors shown here were selected using the criteria $I/\delta I \geq 3$ and $P/\delta P \geq 2$. These thresholds differ from those adopted for the magnetic-field strength analysis and are chosen to better illustrate the overall magnetic-field morphology. The CO\,(1--0) contours are reproduced from Figure~1 of \citet{shepherd1998} with permission from the American Astronomical Society. (b) Mass-to-flux ratio, $\lambda$, expressed in units of the critical value (color scale). (c) Alfv\'en Mach number, $\mathcal{M}_{\rm A}$ (color scale). In all panels, the cyan filled circle in the lower left indicates the JCMT 850~$\mu$m beam ($14\farcs1$), while the black filled circle in the lower right indicates the OVRO CO\,(1--0) beam ($10^{\prime\prime}$). The cross marks the position of G192.16.
}
\label{fig:BLA}
\end{figure}

Figure~\ref{fig:BLA}(b) shows the spatial distribution of $\lambda$, with a mean value of 0.25, a median of 0.15, and a MAD of 0.05. Interpreting $\lambda < 1$ as indicating that magnetic support dominates over gravity, these values suggest that most of the region is magnetically supported and therefore unlikely to undergo widespread gravitational collapse leading to new star formation.

Figure~\ref{fig:BLA}(c) presents the spatial distribution of the Alfv\'en Mach number, $\mathcal{M}_A$, with a mean of 0.56, a median of 0.41, and a MAD of 0.12. Overall, the gas is sub-Alfv\'enic ($\mathcal{M}_A < 1$), indicating that the turbulent velocity dispersion is generally smaller than the Alfv\'en speed and that magnetic energy exceeds turbulent energy throughout most of the region. Taken together, these results suggest that magnetic-field energy dominates over both gravitational and turbulent energies across most of this star-forming cloud.

A key caveat of this analysis, however, is the potential systematic bias in the plane-of-sky magnetic-field strength, $B_{\rm pos}$, derived using the DCF method. \citet{pattle2023} argue that DCF estimates may overestimate $B_{\rm pos}$ by a factor of $\sim$3--5 relative to Zeeman measurements. Applying such a correction would increase the inferred values of $\lambda$, although the median $\lambda$ would still remain below unity. However, the median value of $\mathcal{M}_A$ would increase to $\sim1$--2. In this scenario, the magnetic field would still be capable of preventing large-scale gravitational collapse, while turbulent motions could distort the magnetic field and generate local density fluctuations.

Despite substantial uncertainties in the absolute values, the spatial distributions of $\lambda$ and $\mathcal{M}_A$ remain powerful diagnostics for comparing the relative importance of gravity, turbulence, and magnetic fields across different subregions. For example, in the central pixel (marked by the cross indicating the position of the G192.16 B3 protostar), corresponding to a spatial scale of $\sim0.1$~pc, the derived values are $\lambda \approx 1.0$ and $\mathcal{M}_A \approx 1.4$. These values indicate that the turbulence is sufficiently strong to moderately distort the magnetic field and compress the gas, creating conditions favorable for gravitational collapse. This is consistent with the ongoing formation of the B3 protostar in this region, while the magnetic field remains strong enough to regulate the cloud on larger scales.

\subsection{Magnetic field morphology}  \label{sec:morphology}

The magnetic-field morphology in G192.16 has previously been investigated using SMA 0.88~mm continuum polarization observations with a spatial resolution of $\sim2\arcsec$ \citep{liu2013,zhang2014}. These observations probe the magnetic-field structure on scales of $\sim20{,}000$~AU toward the central region of G192.16, comparable to the size of a single pixel (i.e., one magnetic-field vector) in our BISTRO map. They reveal a magnetic field oriented approximately perpendicular to the outflow axis, suggesting that the field configuration may have been modified by rotational motions in the central region.

\begin{figure}[h]
\centering 
\gridline{\fig{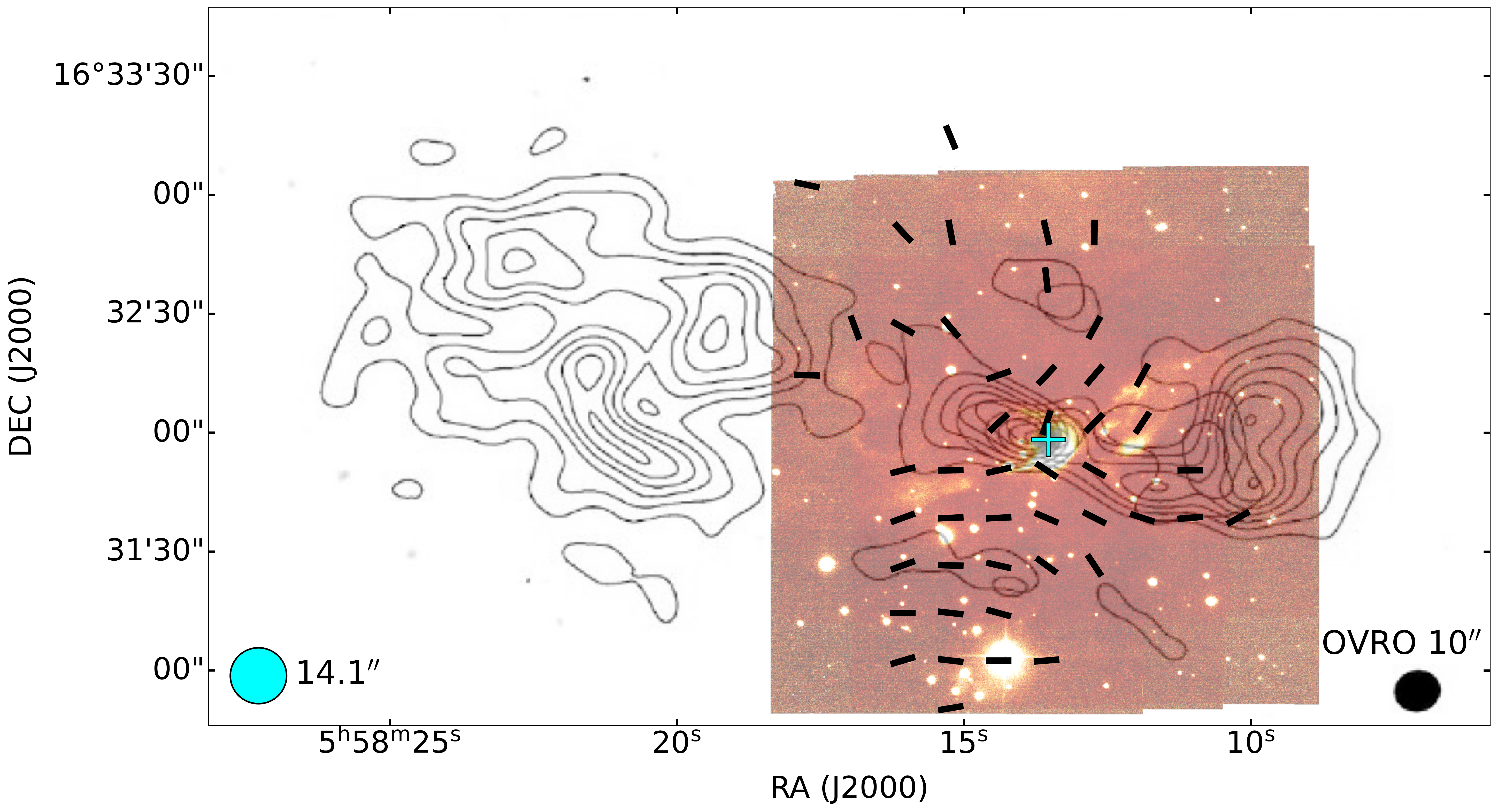}{0.48\textwidth}{}
          \fig{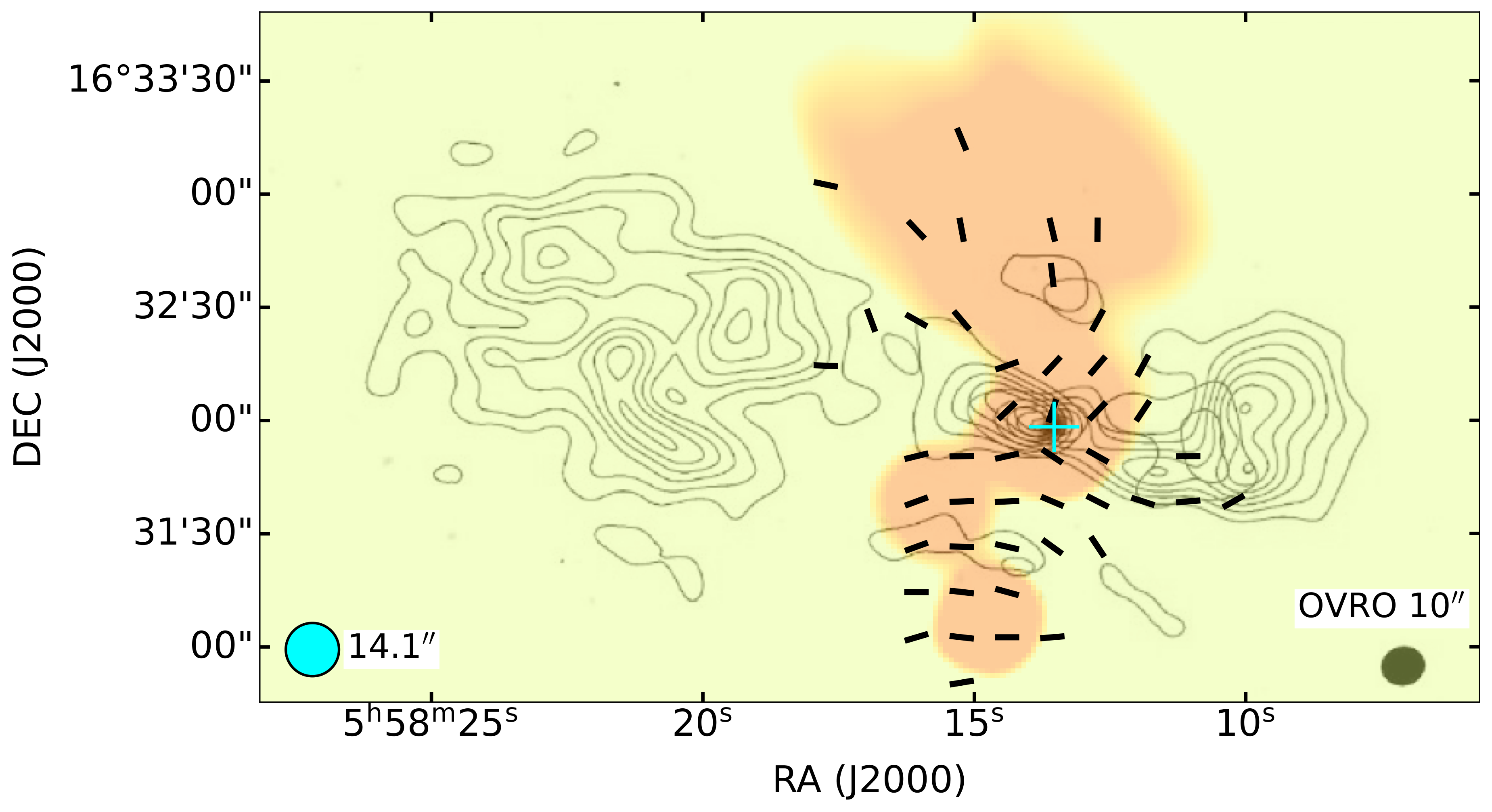}{0.48\textwidth}{}}
\caption{
The left panel presents a composite image highlighting the outflow activity. It combines K-band data (red color scale) from \citet{varricatt2010} with CO~(1--0) molecular line emission (black contours) from Figure~1 of \citet{shepherd1998}. 
The right panel shows the 12.082~$\mu$m WISE W3-band image with an angular resolution of 6.5$\arcsec$. The black bars represent the magnetic-field vectors inferred from our 850~$\mu$m polarization observations, shown for pixels satisfying $I/\delta I \geq 3$ and $P/\delta P \geq 2$. These criteria differ from those adopted in the magnetic-field strength analysis and are applied here to better illustrate the overall magnetic-field morphology.
}
\label{fig:B_structure}
\end{figure}

On larger scales, however, a different picture emerges. Figure~\ref{fig:B_structure} shows magnetic-field vectors satisfying $I/\delta I \geq 3$ and $P/\delta P \geq 2$, highlighting the overall field morphology. The mean magnetic-field position angle is $87.66^\circ$, closely aligned with the outflow position angle of $\sim80^\circ$ \citep{shepherd1998}. This alignment indicates that the large-scale magnetic field is preferentially oriented along the outflow direction, similar to the configuration observed in NGC~2071IR in Orion~B \citep{lyo2021}. 

To evaluate the relative importance of the magnetic field and the outflow, we compare their energy densities. Adopting a mean plane-of-sky magnetic-field strength of \(B_{\rm pos}=215~\mu{\rm G}\), we estimate the magnetic-field energy density as
\begin{equation}
u_{\rm B}
=
\frac{B^{2}}{8\pi}
=
2.98 \times 10^{-9}~{\rm erg~cm^{-3}},
\end{equation}
where \(B=(4/\pi)B_{\rm pos}\), and the factor \(4/\pi\) statistically accounts for random magnetic-field orientations with respect to the line of sight. The derived magnetic energy density is subject to a systematic uncertainty of approximately a factor of four, reflecting the intrinsic uncertainty of the DCF method in estimating the magnetic-field strength.

To estimate the outflow kinetic energy density, we first rescaled the total outflow kinetic energy derived by \citet{shepherd1999} from their adopted distance of 2.0~kpc to our adopted distance of 1.52~kpc, yielding \(E_{\rm outflow}\simeq3.0\times10^{46}~{\rm erg}\). We then approximated the blue- and redshifted outflow lobes as cylinders. The blueshifted lobe has a projected length of \(\sim1.4\)~pc and an average diameter of \(\sim0.45\)~pc, while the redshifted lobe has a projected length of \(\sim0.7\)~pc and an average diameter of \(\sim0.33\)~pc. These dimensions were estimated from the CO channel maps presented in Figure~3 of \citet{shepherd1998}. The corresponding cylindrical volumes are approximately \(6.6\times10^{54}\) and \(1.8\times10^{54}~{\rm cm^3}\) for the blue- and redshifted lobes, respectively, giving a total outflow volume of \(\sim8.3\times10^{54}~{\rm cm^3}\). Dividing the rescaled outflow kinetic energy by the total volume yields a mean outflow kinetic energy density of \(3.5\times10^{-9}~{\rm erg~cm^{-3}}\).

The derived outflow kinetic energy density is uncertain by a factor of a few, primarily because of systematic uncertainties in the adopted excitation temperature, the characteristic temperature of the high-velocity gas (\(\sim25\)--70~K), and the inclination and optical-depth corrections \citep{shepherd1999}. Nevertheless, this value is comparable to the magnetic energy density, \(u_{\rm B}\simeq3.0\times10^{-9}~{\rm erg~cm^{-3}}\). Given the substantial systematic uncertainties associated with both the outflow kinetic energy and the DCF-derived magnetic-field strength, the two energy densities are consistent with being comparable. This result suggests that neither the magnetic field nor the molecular outflow is energetically dominant in the system.

Figure~\ref{fig:B_structure} further reveals that the magnetic-field morphology closely follows the curvature of the bipolar outflow cavity walls traced by both CO(1--0) and near-infrared \(K\)-band emission \citep{shepherd1998, varricatt2010}. This spatial correspondence suggests that the molecular outflow has influenced the local magnetic-field configuration, potentially bending or reorienting the field along the cavity walls. Such a morphology is consistent with a dynamically coupled system in which the magnetic field and outflow interact and mutually influence their evolution.

In addition to the global field alignment, several magnetic-field vectors in the northern region are oriented nearly perpendicular to the outflow axis. These vectors coincide with the northern extended red emission identified in the Palomar Observatory Sky Survey images (Figure~11 of \citealt{shepherd1998}). Although this region has not been studied in detail, it is detected in H\(\alpha\) (6563~\AA), [S~\textsc{ii}] (6730~\AA), and \(K_s\)-band images, while no emission is detected in [Fe~\textsc{ii}] at 1.64~\(\mu\)m or H\(_2\) at 2.12~\(\mu\)m (Figure~5 of \citealt{devine1999}). The region is also prominent in 2MASS \citep{skrutskie2006} and WISE \citep{wright2010} images, including the \(K_s\) (2.159~\(\mu\)m), W1 (3.368~\(\mu\)m), W2 (4.618~\(\mu\)m), W3 (12.082~\(\mu\)m), and W4 (22.194~\(\mu\)m) bands.

The presence of H\(\alpha\) and [S~\textsc{ii}] emission indicates ionized gas, while the absence of [Fe~\textsc{ii}] and H\(_2\) emission suggests that strong shock activity is not present. In addition, the strong 12~\(\mu\)m emission seen in the WISE data, commonly associated with PAHs and warm dust, is consistent with the interpretation that the extended red emission originates from a photodissociation region (PDR) at the interface between an H~\textsc{ii} region and the surrounding molecular cloud. The magnetic-field morphology observed in this area may therefore reflect interactions between the PDR and the broader star-forming environment of G192.16.

\subsection{Polarization properties}
\label{sec:polarization}

Dust polarization provides a powerful probe of grain alignment and magnetic-field structure in star-forming regions. The dependence of polarization fraction on total intensity and wavelength offers complementary insights into grain-alignment efficiency, dust properties, and magnetic-field geometry along the line of sight. Here, we investigate two principal polarization properties of G192.16: the decrease in polarization fraction with increasing total intensity at both 450 and 850~$\mu$m (depolarization), and the spatial variation of the polarization fraction ratio, $P(850)/P(450)$, particularly its decline toward the embedded YSOs. We first characterize the polarization--intensity relations using Rician-mean and conventional power-law fitting, and then examine the polarization spectrum and its possible dependence on the local environment.

\begin{figure}[h]
\gridline{\fig{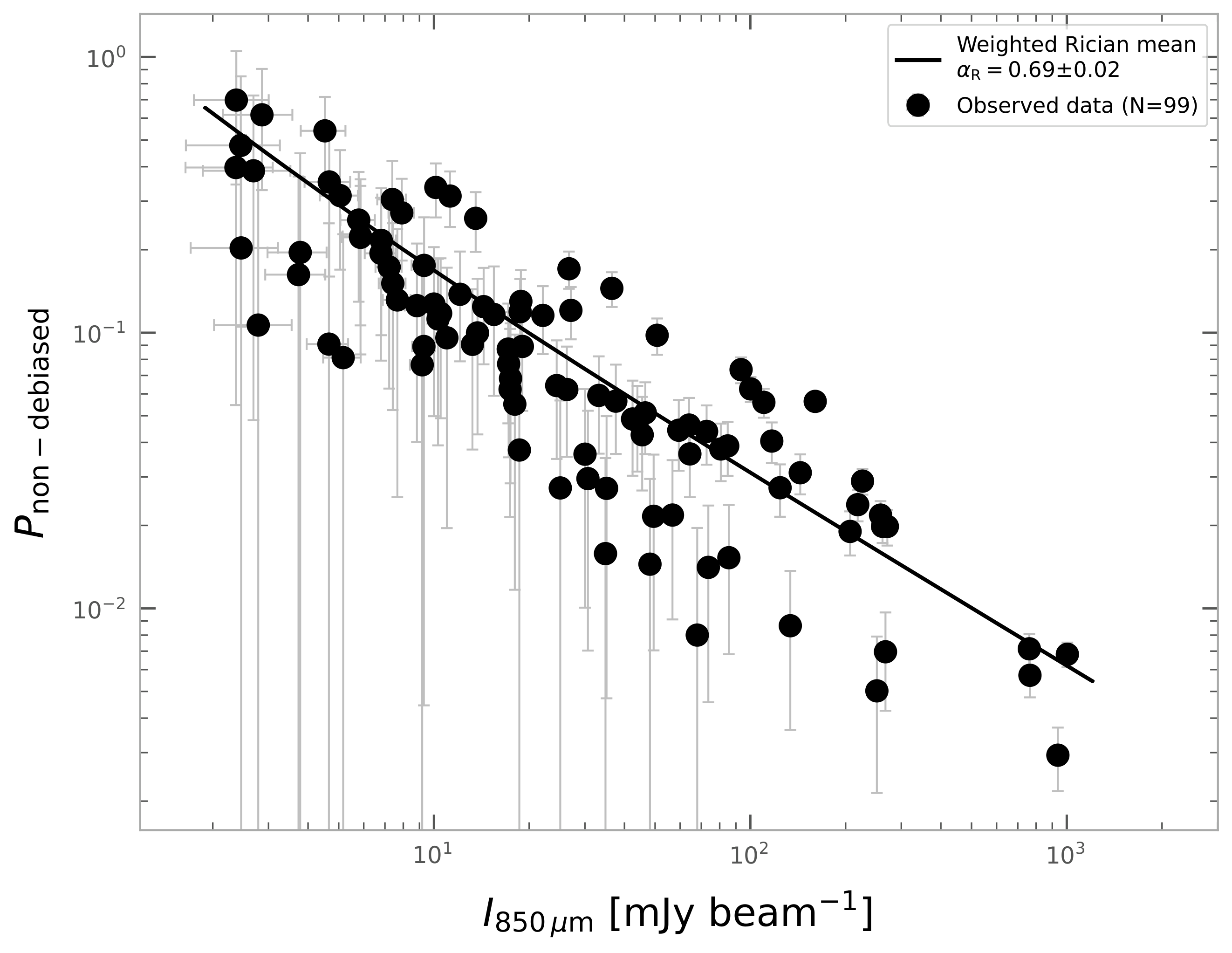}{0.5\textwidth}{}
              \fig{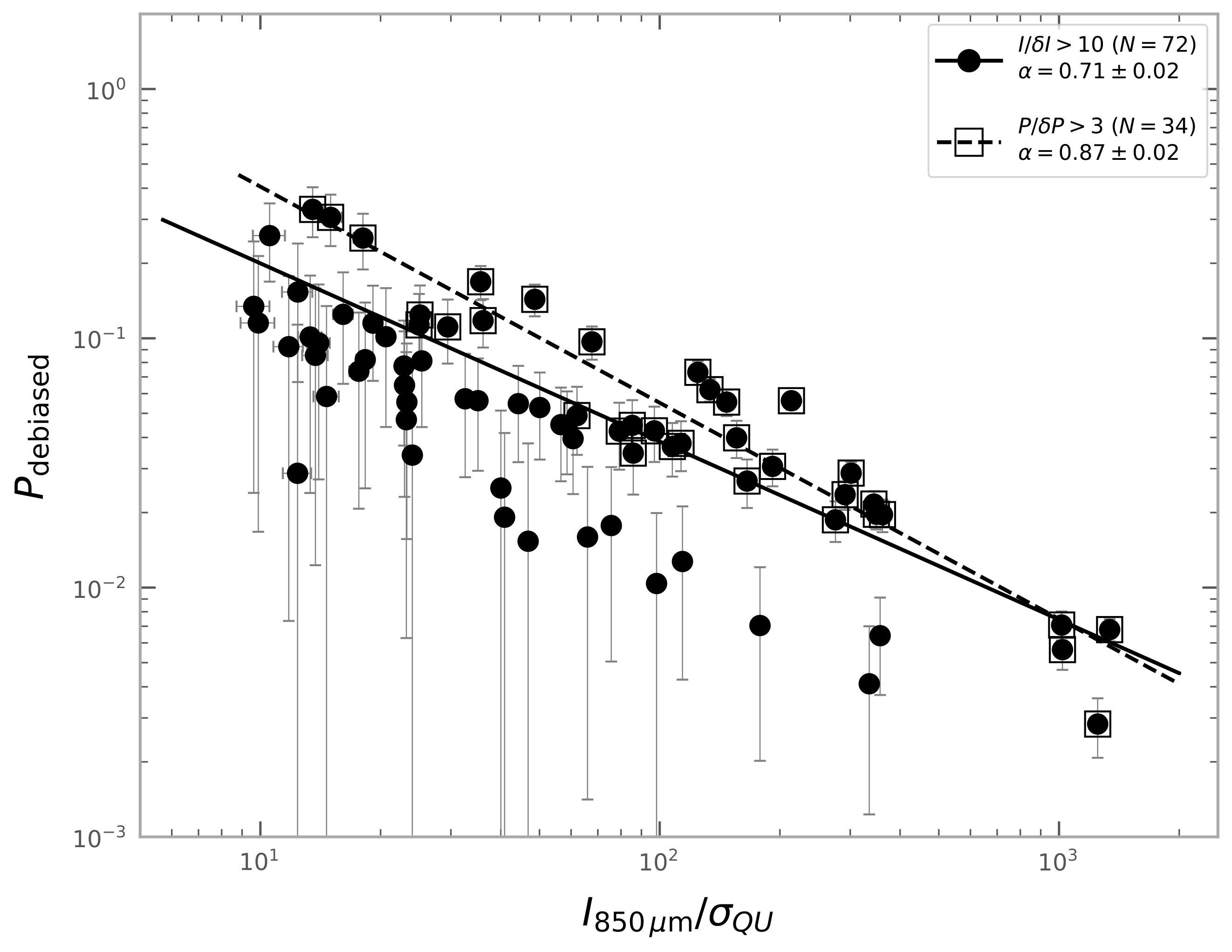}{0.5\textwidth}{}}
\caption{
Polarization fraction as a function of total intensity at 850~$\mu$m within the central $3\arcmin$ region. Left panel: The non-debiased polarization fractions are fitted using an uncertainty-weighted Rician-mean model, incorporating all polarization measurements within the region. The best-fit parameters are $\alpha_{\rm R}=0.69\pm0.02$ and $P_{\sigma_{QU}}=0.88\pm0.10$. Right panel: Conventional power-law fits to the debiased polarization fractions as a function of normalized total intensity, $I/\sigma_{QU}$, with $\sigma_{QU}=0.75~\mathrm{mJy~beam^{-1}}$. Filled circles represent measurements satisfying $I/\delta I\geq10$, yielding $\alpha=0.71\pm0.02$ and $P_{\sigma_{QU}}=1.04\pm0.12$ (solid line). Open squares represent the more restrictive subset additionally satisfying $P/\delta P\geq3$, yielding $\alpha=0.87\pm0.02$ and $P_{\sigma_{QU}}=2.99\pm0.37$ (dashed line). Some lower error bars extend below the logarithmic plotting range and are therefore not shown, while others are smaller than the plotted symbols.
}
\label{fig:IP850}
\end{figure}

\begin{figure}[h]
\gridline{\fig{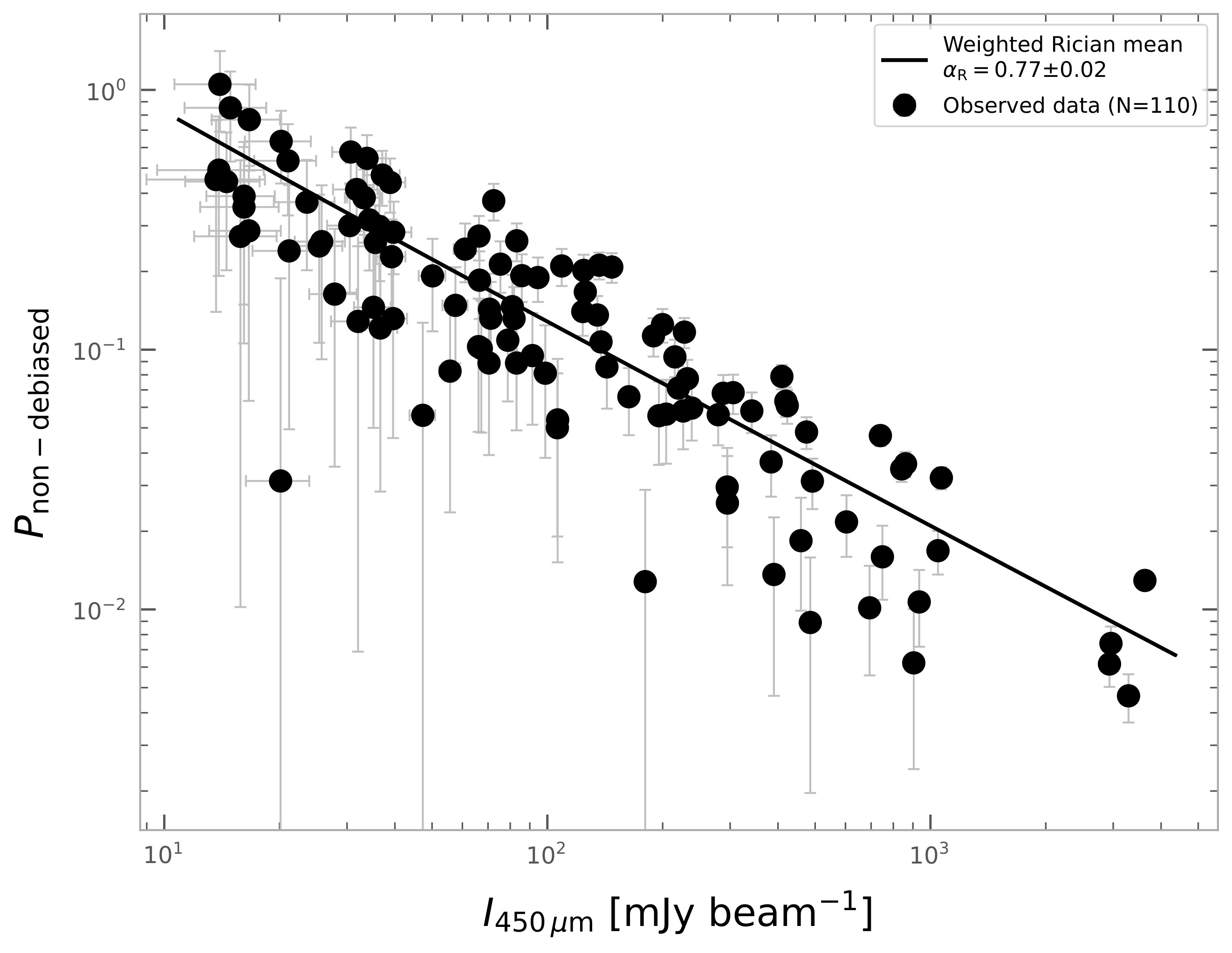}{0.5\textwidth}{}
              \fig{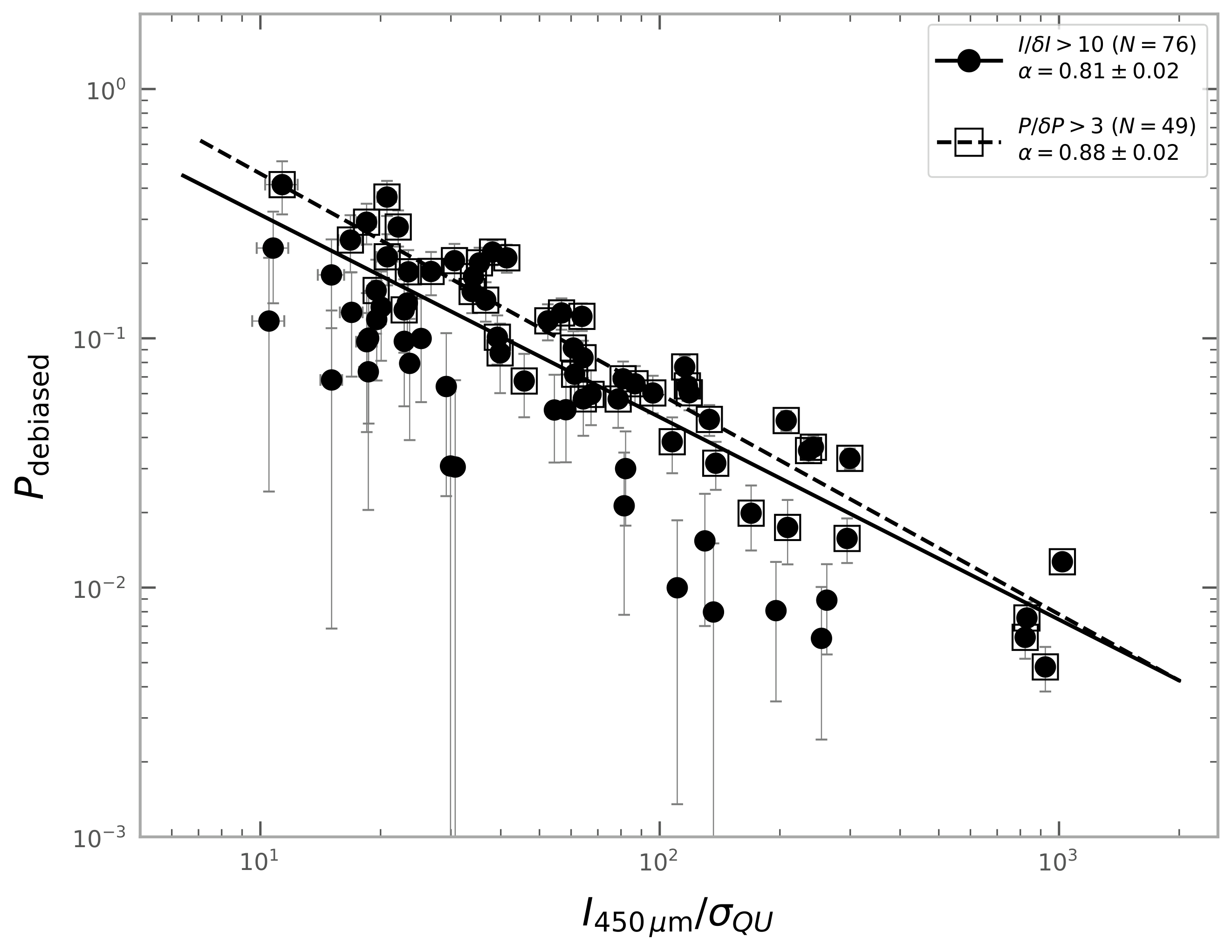}{0.5\textwidth}{}}
\caption{
Polarization fraction as a function of total intensity at 450~$\mu$m within the central $3\arcmin$ region. Left panel: The non-debiased polarization fractions are fitted using an uncertainty-weighted Rician-mean model, incorporating all polarization measurements within the region. The best-fit parameters are $\alpha_{\rm R}=0.77\pm0.02$ and $P_{\sigma_{QU}}=1.63\pm0.14$. Right panel: Conventional power-law fits to the debiased polarization fractions as a function of normalized total intensity, $I/\sigma_{QU}$, with $\sigma_{QU}=3.56~\mathrm{mJy~beam^{-1}}$. Filled circles represent measurements satisfying $I/\delta I\geq10$, yielding $\alpha=0.81\pm0.02$ and $P_{\sigma_{QU}}=2.03\pm0.19$ (solid line). Open squares represent the more restrictive subset additionally satisfying $P/\delta P\geq3$, yielding $\alpha=0.88\pm0.02$ and $P_{\sigma_{QU}}=3.50\pm0.34$ (dashed line). Some lower error bars extend below the logarithmic plotting range and are therefore not shown, while others are smaller than the plotted symbols.
}
\label{fig:IP450}
\end{figure}

Figures~\ref{fig:IP850} and \ref{fig:IP450} show the polarization fraction as a function of total intensity within the central $3\arcmin$ region at 850 and 450~$\mu$m, respectively. The left panels present Rician-mean fits to the non-debiased polarization fractions, while the right panels show conventional power-law fits to the debiased polarization fractions. Following \citet{pattle2019}, we model the observed polarization fractions using the expectation value of the Rician distribution, which accounts for the positive statistical bias in polarized intensity arising from Gaussian noise in Stokes $Q$ and $U$. Unlike conventional analyses based on debiased polarization fractions, this approach retains low-significance polarization measurements without imposing an additional polarization signal-to-noise threshold, thereby reducing the selection bias associated with excluding such measurements \citep{lyo2021}. 

The expected observed polarization fraction is given by
\begin{equation}
P_{\rm Rice}(I)
=
\sqrt{\frac{\pi}{2}}
\left(\frac{I}{\sigma_{QU}}\right)^{-1}
L_{1/2}
\left[
-\frac{P_{\sigma_{QU}}^2}{2}
\left(\frac{I}{\sigma_{QU}}\right)^{2(1-\alpha_{\rm R})}
\right],
\end{equation}
where $L_{1/2}$ is the generalized Laguerre function of order $1/2$, $\sigma_{QU}$ is the rms noise in Stokes $Q$ and $U$, $P_{\sigma_{QU}}$ is the normalization of the intrinsic polarization--intensity relation at $I=\sigma_{QU}$, and $\alpha_{\rm R}$ is the depolarization index. Since the rms noise levels in Stokes $Q$ and $U$ are nearly identical, we adopt a single representative value of $\sigma_{QU}$ at each wavelength.

We perform uncertainty-weighted least-squares fitting of the Rician-mean model, assigning each measurement a weight proportional to $1/\delta P^2$, where $\delta P$ is the uncertainty in the observed polarization fraction propagated from the measured Stokes parameters. This procedure retains low-significance measurements while reducing their relative influence according to their uncertainties.

At 850~$\mu$m, we include all 99 polarization measurements within the central $3\arcmin$ region and adopt $\sigma_{QU}=0.75~\mathrm{mJy~beam^{-1}}$. The fit yields $\alpha_{850,\rm R}=0.69\pm0.02$ and $P_{850,\sigma_{QU}}=0.88\pm0.10$. At 450~$\mu$m, using 110 measurements and $\sigma_{QU}=3.56~\mathrm{mJy~beam^{-1}}$, we obtain $\alpha_{450,\rm R}=0.77\pm0.02$ and $P_{450,\sigma_{QU}}=1.63\pm0.14$. The quoted uncertainties represent formal fitting errors and do not account for potential systematic uncertainties or spatial correlations between neighboring measurements.

For comparison, we also fit the debiased polarization fractions using the conventional power-law relation,
\begin{equation}
P=P_{\sigma_{QU}}
\left(\frac{I}{\sigma_{QU}}\right)^{-\alpha},
\end{equation}
where $P_{\sigma_{QU}}$ is the normalization at $I=\sigma_{QU}$ and $\alpha$ is the corresponding depolarization index. We perform uncertainty-weighted nonlinear least-squares fitting for two data selections: measurements satisfying $I/\delta I\geq10$, and a more restrictive subset additionally satisfying $P/\delta P\geq3$. The resulting fits are shown in the right panels of Figures~\ref{fig:IP850} and \ref{fig:IP450}.

At 850~$\mu$m, the 72 measurements satisfying $I/\delta I\geq10$ yield $\alpha_{850}=0.71\pm0.02$ and $P_{850,\sigma_{QU}}=1.04\pm0.12$. Applying the additional criterion $P/\delta P\geq3$ reduces the sample to 34 measurements and gives $\alpha_{850}=0.87\pm0.02$ and $P_{850,\sigma_{QU}}=2.99\pm0.37$. A similar trend is found at 450~$\mu$m, where the 76 intensity-selected measurements yield $\alpha_{450}=0.81\pm0.02$ and $P_{450,\sigma_{QU}}=2.03\pm0.19$, while the more restrictive sample of 49 measurements gives $\alpha_{450}=0.88\pm0.02$ and $P_{450,\sigma_{QU}}=3.50\pm0.34$. The steeper slopes obtained after imposing the polarization signal-to-noise threshold demonstrate the sensitivity of conventional power-law fitting to sample selection. In particular, requiring $P/\delta P\geq3$ preferentially excludes low-polarization measurements, potentially biasing the inferred polarization--intensity relation \citep{lyo2021}.

Both fitting methods reveal a clear decrease in polarization fraction with increasing total intensity at 450 and 850~$\mu$m, establishing depolarization as a common feature of G192.16. However, the inferred indices depend on the fitting method and sample selection. \citet{pattle2019} demonstrated that Rician-mean fitting can mitigate positive polarization bias but identified limitations in recovering relatively steep intrinsic polarization--intensity relations. More recently, \citet{pattle2025} discussed how conventional power-law fitting may overestimate the intrinsic depolarization index, whereas Rician-mean fitting may underestimate it for relatively steep slopes ($\alpha\gtrsim0.6$). Since our Rician-mean indices exceed approximately 0.6 at both wavelengths, they should not necessarily be regarded as unbiased estimates of the intrinsic slopes. We therefore consider the two fitting methods complementary approaches to characterizing the observed depolarization.

The Rician-mean fits yield a slightly shallower depolarization index at 850~$\mu$m ($\alpha_{850,\rm R}=0.69$) than at 450~$\mu$m ($\alpha_{450,\rm R}=0.77$), corresponding to $\Delta\alpha_{\rm R}=0.08$. A similar wavelength ordering is found in the conventional power-law fits, although the magnitude of the difference depends on the selection criteria. This suggests that the polarization fraction may decline somewhat more slowly with increasing intensity at the longer wavelength. Nevertheless, the difference is modest and should be interpreted cautiously because the formal fitting uncertainties do not account for possible systematic biases or correlations between the datasets.

The observed depolarization does not necessarily indicate a reduction in grain-alignment efficiency alone. Variations in magnetic-field geometry, beam and line-of-sight averaging, dust properties, and the local radiation environment may also contribute.
Furthermore, spatial filtering in ground-based POL-2 observations may preferentially remove extended Stokes $I$ emission, potentially affecting the derived polarization fractions, particularly in diffuse regions \citep{mairs2015}. Although our analysis focuses on the central $\sim3\arcmin$ region, where POL-2 DAISY observations provide their highest sensitivity, spatial-filtering effects cannot be entirely excluded. Consistent observing and map-making procedures at both wavelengths may mitigate some systematic differences, but differences in sensitivity and wavelength-dependent filtering remain possible. Thus, while the polarization--intensity relations establish depolarization at both wavelengths, its physical origin likely involves a combination of grain alignment, dust properties, magnetic-field structure, and observational effects.

To investigate the wavelength dependence of polarization, we compare the polarization fractions at 450 and 850~$\mu$m on a pixel-by-pixel basis. This analysis complements the polarization--intensity relations by examining whether the relative fractional polarization at the two wavelengths varies with the local environment, particularly near the embedded YSOs.

\begin{figure}[t]
\centering 
\includegraphics[scale=0.5]{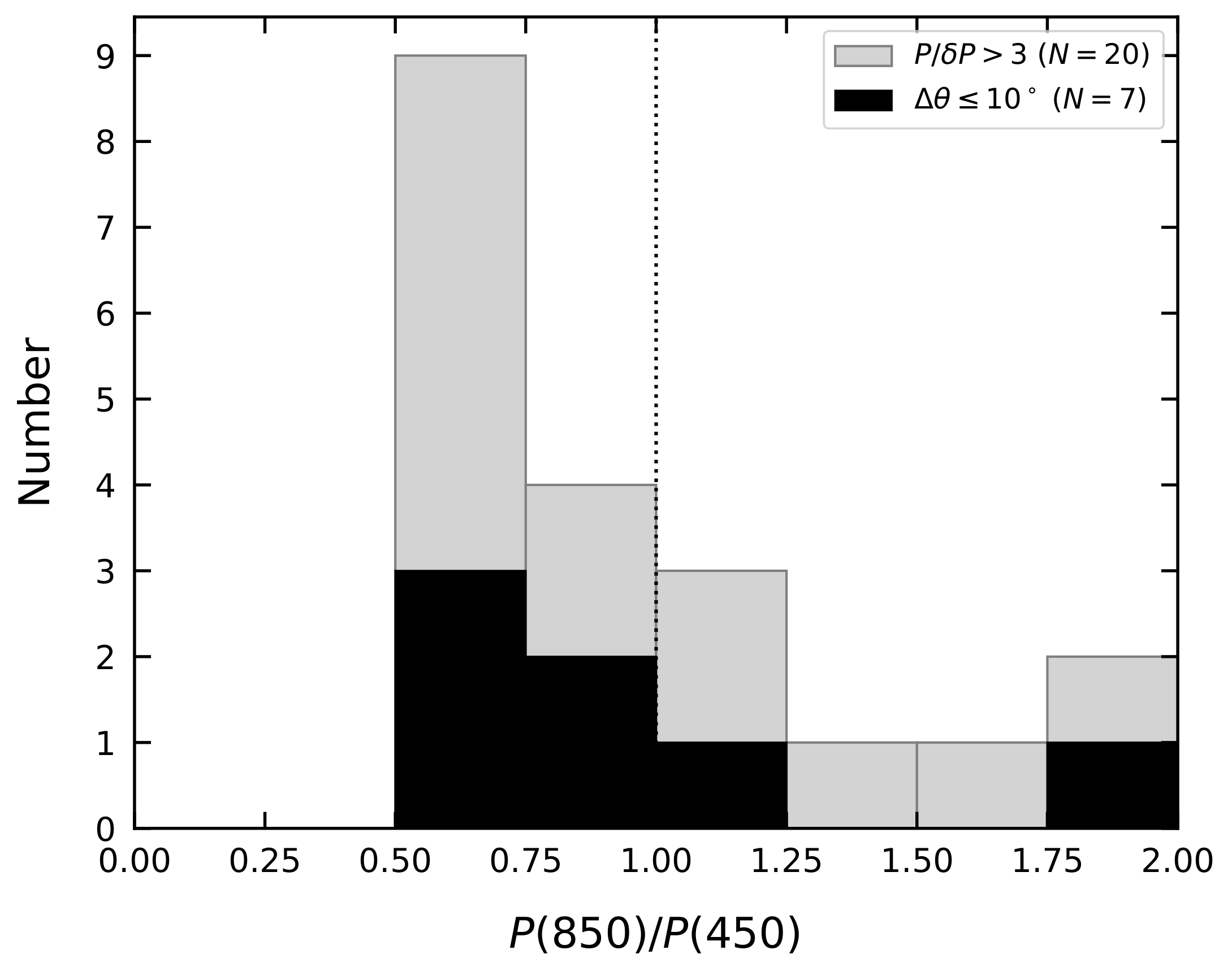}
\caption{
Distribution of the polarization fraction ratio, $P(850)/P(450)$, for matched pixels within the central $3\arcmin$ region of G192.16. Gray histograms represent the 20 pixels satisfying $P/\delta P\geq3$ at both wavelengths, yielding a median ratio of $0.82\pm0.23$. Black histograms indicate the subset of seven pixels additionally satisfying the polarization position-angle difference criterion $|\Delta\theta|=|\theta_{850}-\theta_{450}|\leq10^\circ$, with a median ratio of $0.94\pm0.33$. The quoted uncertainties represent the median absolute deviations (MADs). The vertical dotted line marks $P(850)/P(450)=1$, corresponding to equal polarization fractions at the two wavelengths.
}
\label{fig:Pol_hist}
\end{figure}

For 20 matched pixels satisfying $P/\delta P\geq3$ at both wavelengths, we obtain a median polarization fraction ratio of $P(850)/P(450)=0.82\pm0.23$, spanning approximately 0.5--2.0 (Figure~\ref{fig:Pol_hist}). The quoted dispersion represents the median absolute deviation (MAD). Following previous studies of submillimeter polarization spectra \citep{vaillancourt2012,gandilo2016}, we further select seven pixels with polarization position-angle differences of $|\Delta\theta|=|\theta_{850}-\theta_{450}|\leq10^\circ$, obtaining a median ratio of $0.94\pm0.33$. This criterion is intended to reduce potential wavelength-dependent geometric effects, although similar projected polarization angles do not necessarily exclude differences in magnetic-field structure along the line of sight. Figure~\ref{fig:BField450850} compares the plane-of-sky magnetic-field orientations at the two wavelengths, highlighting regions of agreement and disagreement. These median ratios suggest a relatively flat polarization spectrum on average, although the substantial pixel-to-pixel variations indicate that the wavelength dependence of polarization is not spatially uniform.

Nearly flat submillimeter polarization spectra have also been reported in other molecular clouds. For example, \citet{gandilo2016} measured median polarization fraction ratios of $P_{250}/P_{350}=1.02\pm0.09$, $P_{500}/P_{350}=0.93\pm0.06$, and $P_{850}/P_{350}=1.07\pm0.15$ toward Vela~C, indicating relatively weak wavelength dependence between 250 and 850~$\mu$m. Such behavior is broadly consistent with theoretical models of polarized dust emission. In particular, \citet{bethell2007} predicted an approximately flat polarization spectrum at wavelengths longer than $\sim400~\mu$m in clumpy molecular clouds, corresponding to $P(850)/P(450)\sim1$, and demonstrated that sufficiently large grains can remain efficiently aligned even in relatively shielded regions. Similarly, the Astrodust framework developed by \citet{draine2021a,draine2021b,draine2021c} incorporates silicate and carbonaceous materials into a composite grain population, together with a separate population of small grains such as PAHs. Under standard diffuse-ISM conditions, this framework generally predicts a relatively flat far-infrared to submillimeter polarization spectrum because the polarized and total dust emissivities have similar wavelength dependences. Importantly, this model does not require a separate population of independently aligned carbonaceous grains, for which compelling observational evidence remains lacking. Although the models of \citet{bethell2007} and \citet{draine2021a,draine2021b,draine2021c} adopt different dust compositions and physical assumptions, both provide possible explanations for the relatively weak wavelength dependence of polarization observed in G192.16.

\begin{figure}[h]
\gridline{\fig{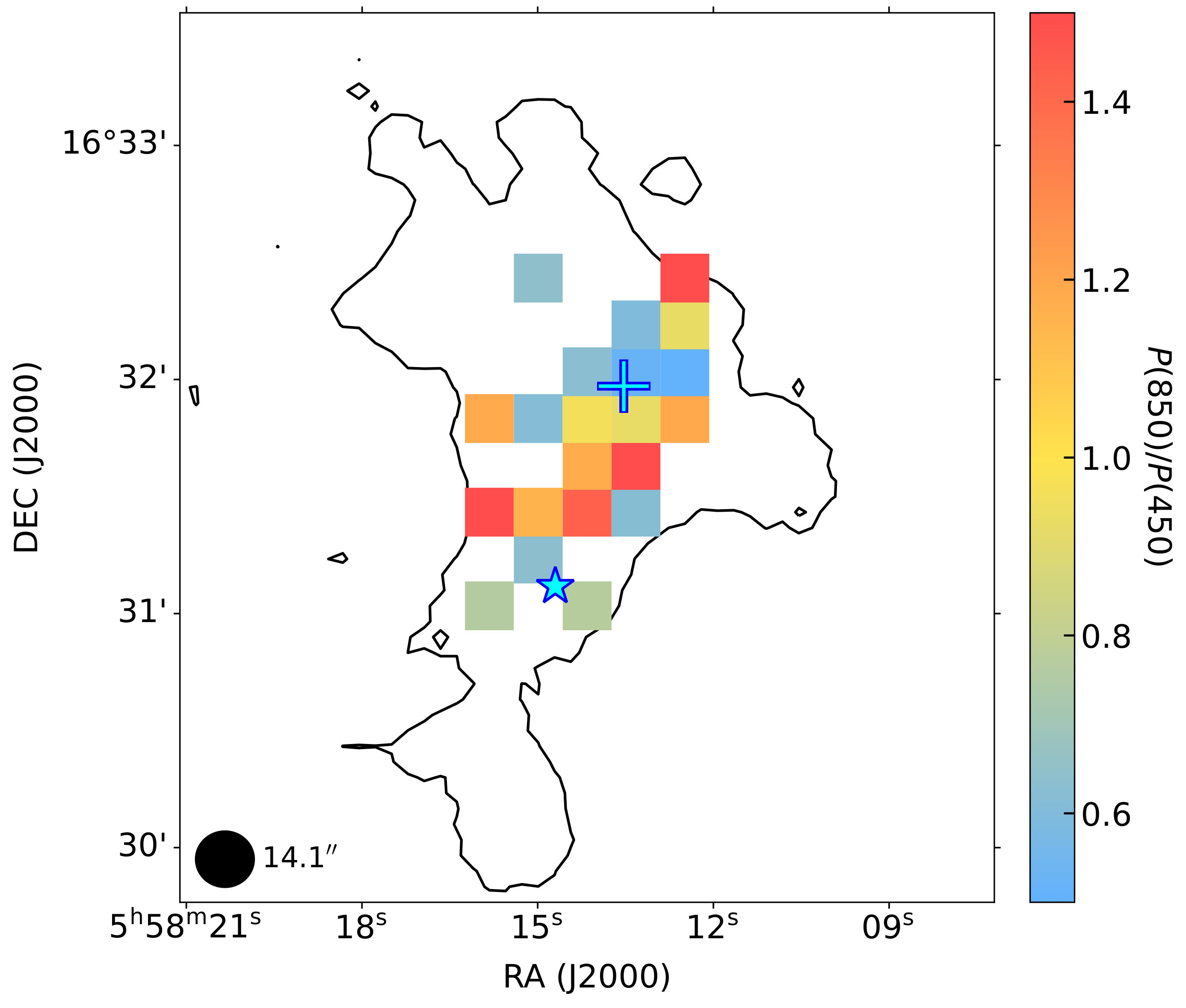}{0.45\textwidth}{}
              \fig{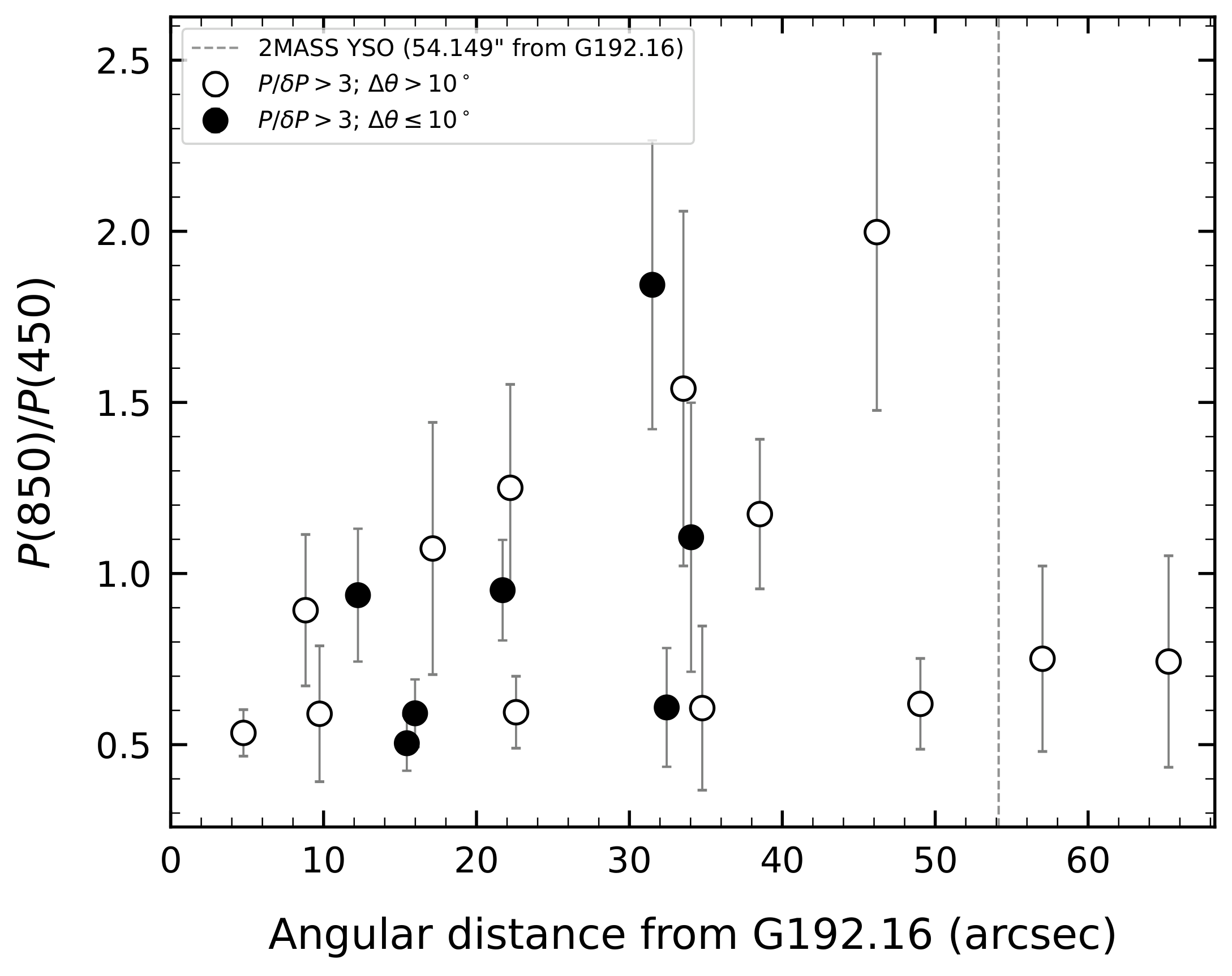}{0.49\textwidth}{}}
\caption{
Spatial variation of the polarization fraction ratio, $P(850)/P(450)$, in G192.16, derived from 20 matched pixels satisfying $P/\delta P\geq3$ at both wavelengths. Left panel: Spatial distribution of $P(850)/P(450)$, with colors indicating the polarization fraction ratio according to the color scale. The plus sign and star mark the positions of the central B3 YSO, G192.16, and 2MASS~J05581473+1631070, respectively. Right panel: Polarization fraction ratio as a function of projected angular distance from the central YSO, G192.16. Filled circles represent the seven pixels with polarization position-angle differences of $|\Delta\theta|=|\theta_{850}-\theta_{450}|\leq10^\circ$, while open circles represent the remaining pixels with $|\Delta\theta|>10^\circ$. Vertical error bars indicate the uncertainties in the polarization fraction ratios. The vertical dashed line marks the projected angular separation of $54.1\arcsec$ between G192.16 and the second YSO. 
}
\label{fig:PolRatio_map}
\end{figure}

Despite its relatively flat median polarization spectrum, G192.16 exhibits a spatial variation in the polarization fraction ratio, $P(850)/P(450)$, which tends to decrease toward the two embedded YSOs. Figure~\ref{fig:PolRatio_map} shows the spatial distribution of the ratio and its dependence on projected angular distance from the central B3 YSO, G192.16. In the left panel, relatively low ratios are found near both the central YSO, marked by a plus sign, and 2MASS~J05581473+1631070, marked by a star. The right panel shows a general increase in the ratio with projected distance from the central YSO, together with a local decrease near the second YSO. These results suggest that the wavelength dependence of polarization varies across the region, despite the nearly flat median spectrum.

Within approximately $20\arcsec$ ($\sim0.15$~pc) of the central YSO, $P(850)/P(450)$ is predominantly below unity, indicating a higher fractional polarization at 450~$\mu$m than at 850~$\mu$m. One possible explanation is the influence of local stellar radiation on dust heating and grain alignment. According to radiative-torque alignment (RAT) theory \citep{lazarian2007,hoang2008,andersson2015}, stronger and more anisotropic radiation fields can enhance grain alignment under favorable physical conditions. Near the YSOs, enhanced radiation may increase both dust temperatures and the alignment efficiency of grains contributing to the polarized emission. If warmer, efficiently aligned dust contributes proportionally more to the polarization fraction at 450~$\mu$m than at 850~$\mu$m, the resulting ratio may decrease below unity. However, enhanced alignment alone does not necessarily produce a wavelength-dependent polarization fraction; differences in the relative spectral contributions of polarized and total dust emission are also required.

This interpretation is qualitatively consistent with the heterogeneous dust scenario discussed by \citet{hildebrand1999}, in which dust populations with different temperatures and polarization properties contribute differently to the observed polarization spectrum. \citet{bethell2007} also suggested that radiation from embedded stars could introduce additional warm, aligned dust populations and modify the polarization spectrum, although their models did not explicitly include embedded radiation sources or predict spatial variations around YSOs. A useful observational comparison is provided by the recent multiwavelength polarization study of L43 by \citet{scheiter2026}, who reported a median ratio of $P(850)/P(450)=0.41\pm0.13$ toward the YSO-associated region RNO~91, compared with $0.51\pm0.11$ toward the neighboring starless core L43E. Although this difference is modest relative to the observed dispersions, the lower ratio toward the YSO is qualitatively consistent with the trend observed in G192.16. Their radiative-transfer simulations further showed that line-of-sight dust temperature variations can significantly affect the polarization spectrum, but could not fully reproduce the observed negative spectral slopes through temperature variations alone, suggesting that magnetic-field geometry may also play an important role. Thus, the lower ratios near the YSOs in G192.16 may reflect the combined effects of radiation-dependent grain alignment, dust temperature variations, and line-of-sight magnetic-field structure.

In contrast, the outer regions of G192.16 exhibit polarization fraction ratios above unity, indicating that the fractional polarization tends to increase toward longer wavelengths. Similar rising submillimeter polarization spectra have been reported in other molecular clouds. For example, \citet{vaillancourt2012} found a median ratio of $P_{850}/P_{350}=1.7\pm0.6$ across 17 molecular clouds for measurements with polarization position-angle differences of $\leq10^\circ$. Such wavelength dependence may arise from variations in dust temperature, composition, and alignment properties along the line of sight. Earlier models involving separate silicate and carbonaceous grain populations demonstrated that rising polarization spectra can occur when cooler, aligned silicate grains contribute an increasing fraction of the emission at longer wavelengths, while warmer, predominantly unaligned carbonaceous grains contribute mainly to the total intensity \citep{draine2009}. These models do not require a separate population of aligned carbonaceous grains. More recently, \citet{seifried2025} demonstrated that differences in the emissivity spectral indices of silicate and carbonaceous grains can produce rising long-wavelength polarization spectra, while temperature and density variations along the line of sight further modify their shapes.

The rising polarization spectrum in the outer regions may reflect differences in the relative contributions and emissivity properties of dust populations. However, as discussed above, the standard Astrodust framework generally predicts a relatively flat submillimeter polarization spectrum under diffuse-ISM conditions. The observed ratios above unity may therefore indicate departures from the dust properties assumed in this framework or additional wavelength-dependent effects, such as line-of-sight depolarization. Although the radiation field from the central YSO weakens with increasing distance, the external interstellar radiation field may continue to maintain grain alignment through RATs, particularly in less shielded regions. Thus, the higher polarization ratios in the outer regions do not necessarily imply changes in grain-alignment efficiency alone. Variations in dust emissivity and magnetic-field structure along the line of sight may also affect the relative polarization fractions at the two wavelengths, even when their observed polarization position angles are similar. Consequently, the spatial variation of $P(850)/P(450)$ may reflect the combined effects of dust properties, radiation-dependent grain alignment, and magnetic-field geometry, rather than a single physical mechanism.

In summary, our dual-wavelength polarization analysis reveals two principal observational trends: a decrease in polarization fraction with increasing total intensity at both 450 and 850~$\mu$m, and a tendency for the polarization fraction ratio, $P(850)/P(450)$, to decrease toward the embedded YSOs. The Rician-mean fits characterize the intensity-dependent depolarization at both wavelengths, while the polarization ratios indicate a relatively flat spectrum on average, with spatial variations between the central and outer regions. The lower ratios near the YSOs may be associated with enhanced contributions from warmer, efficiently aligned dust under stronger local radiation fields, whereas the higher ratios in the outer regions may reflect differences in dust emissivity properties or wavelength-dependent line-of-sight depolarization. Although these trends suggest that the polarization spectrum is sensitive to local environmental conditions, the present two-wavelength observations cannot uniquely distinguish among the effects of dust composition, grain alignment, and magnetic-field geometry. Additional multiwavelength polarization observations, combined with polarized dust radiative-transfer modeling, are needed to determine their relative contributions.

\section{Summary}  \label{sec:summary}

G192.16 is one of the few known massive B-type young stellar objects that hosts both a powerful bipolar outflow extending up to $\sim7~\mathrm{pc}$ and a compact accretion disk with a radius of $\sim70~\mathrm{AU}$, making it an ideal laboratory for investigating the role of magnetic fields in disk--outflow systems of massive protostars. Previous SMA 0.88~mm polarization observations at $\sim2\arcsec$ resolution revealed a magnetic field orientation perpendicular to the outflow axis, suggesting interaction with disk rotation. However, the limited number of detected polarization vectors prevented robust constraints on the magnetic-field strength and its dynamical importance. 

In this work, using wide-field JCMT POL-2 observations at 450 and 850~$\mu$m, we map the magnetic-field structure over a $\sim3\arcmin$ ($\sim1.4~\mathrm{pc}$) region and derive its strength distribution on these scales. We find that the large-scale magnetic field is aligned parallel to the outflow axis, in contrast to the small-scale results, revealing a clear scale-dependent transition in magnetic-field morphology and highlighting the importance of multi-scale observations for understanding magnetic regulation in massive star formation.

Our principal findings on the magnetic-field structure and polarization properties, along with their implications for massive star formation, are summarized as follows:

\begin{enumerate}

	\item Using the DCF method, we estimate a median plane-of-sky magnetic-field strength of {\it B$_{\rm pos}$} = 156~$\pm$~37~$\mu$G (median and MAD), with significant spatial variations ranging from 63 to 894~$\mu$G within the central $\sim$0.4~pc region.
        
	\item Using the derived magnetic-field strengths, we estimate the normalized mass-to-flux ratio ($\lambda$) and the Alfv\'en Mach number ($\mathcal{M}_{A}$) to assess the relative dynamical importance of magnetic fields, gravity, and turbulence. The mass-to-flux ratio has a mean of 0.25, a median of 0.15, and a median absolute deviation (MAD) of 0.05, while the Alfv\'en Mach number has a mean of 0.56, a median of 0.41, and a MAD of 0.12. These results indicate that most of the region is magnetically subcritical ($\lambda<1$) and sub-Alfv\'enic ($\mathcal{M}_{A}<1$), suggesting that magnetic fields provide substantial support against gravity and play a dynamically important role relative to turbulent motions across much of the cloud.
However, toward the central region on a scale of $\sim0.1~\mathrm{pc}$, the derived values increase to $\lambda \approx 1.0$ and $\mathcal{M}_{A} \approx 1.4$, indicating approximately magnetically critical and moderately super-Alfv\'enic conditions. These values suggest that gravity becomes increasingly important relative to magnetic support, while turbulent motions are sufficiently strong to distort the magnetic field and produce local density enhancements, creating conditions favorable for gravitational collapse. This is consistent with the ongoing formation of the G192.16 B3 protostar in this region. 

	\item We find that the large-scale magnetic field is closely aligned with the bipolar outflow, with a mean position angle
of $87.66^\circ$ compared with the outflow axis at $\sim80^\circ$. 
Meanwhile, the magnetic-field morphology closely follows the curved bipolar outflow cavity walls, suggesting that outflow-related motions may have modified the local field configuration. The estimated magnetic and outflow kinetic energy densities, $u_{\rm B}\simeq3.0\times10^{-9}~\mathrm{erg~cm^{-3}}$ and
$u_{\rm outflow}\simeq3.5\times10^{-9}~\mathrm{erg~cm^{-3}}$, respectively, are comparable within their substantial systematic uncertainties, suggesting that neither component is clearly energetically dominant. Together, the energetic and morphological evidence is consistent with a dynamically coupled system in which the large-scale magnetic field may have influenced angular-momentum transport during core
collapse, while the outflow may have subsequently modified the magnetic-field configuration locally. Localized deviations from the global alignment are also present, particularly in the northern region, where several magnetic-field vectors are oriented nearly perpendicular to the outflow axis. These vectors coincide with an extended emission region whose multi-wavelength properties are consistent with a possible PDR at the interface between ionized gas and the surrounding molecular cloud. The field morphology in this region may therefore reflect additional interactions between the PDR and the ambient star-forming environment. Overall, the magnetic-field structure of G192.16 appears to reflect the combined influence of the large-scale field, molecular outflow, and local environmental interactions across different spatial scales.

	\item Our dual-wavelength polarization analysis reveals two principal results: a decrease in polarization fraction with increasing total intensity at both 450 and 850~$\mu$m (depolarization), and a tendency for the polarization fraction ratio, $P(850)/P(450)$, to decrease toward the two embedded YSOs. The uncertainty-weighted Rician-mean fits yield depolarization indices of $\alpha_{450,\rm R}=0.77\pm0.02$ and $\alpha_{850,\rm R}=0.69\pm0.02$, indicating a slightly shallower polarization--intensity relation at 850~$\mu$m, although this difference may be affected by systematic uncertainties. A pixel-by-pixel comparison yields a median ratio of $P(850)/P(450)=0.82\pm0.23$ for 20 matched pixels and $0.94\pm0.33$ for seven pixels with polarization position-angle differences of $|\Delta\theta|\leq10^\circ$, suggesting a relatively flat polarization spectrum on average within the uncertainties. Nevertheless, the ratio exhibits a spatial trend, with values predominantly below unity near the two embedded YSOs and above unity in the outer regions. The lower ratios near the YSOs may reflect enhanced contributions from warmer, efficiently aligned dust associated with stronger local radiation fields, potentially through radiative-torque alignment (RAT). In contrast, the higher ratios in the outer regions may arise from differences in dust emissivity properties or wavelength-dependent line-of-sight depolarization associated with magnetic-field structure. Overall, these findings suggest that the polarization spectrum of G192.16 is sensitive to local environmental conditions, with its spatial variations potentially reflecting the combined effects of dust properties, radiation-dependent grain alignment, and magnetic-field geometry. However, their relative contributions remain uncertain.
	
\end{enumerate}

\begin{acknowledgments}
This research was supported by the Korea Astronomy and Space Science Institute under the R\&D program(Project No. 2026-1-844-00) supervised by the Korea AeroSpace Administration.
The James Clerk Maxwell Telescope is operated by the East Asian Observatory on behalf of The National Astronomical Observatory of Japan; Academia Sinica Institute of Astronomy and Astrophysics; the Korea Astronomy and Space Science Institute; the National Astronomical Research Institute of Thailand; Center for Astronomical Mega-Science (as well as the National Key R\&D Program of China with No. 2017YFA0402700). Additional funding support is provided by the Science and Technology Facilities Council of the United Kingdom and participating universities and organizations in the United Kingdom and Canada. Additional funds for the construction of SCUBA-2 were provided by the Canada Foundation for Innovation. 

\end{acknowledgments}

\end{document}